\documentclass[a4paper,11pt]{article}
\usepackage{jheppub} 
\usepackage{lineno}
\usepackage{simpler-wick}
\usepackage{latexsym}
\usepackage[utf8]{inputenc}
\usepackage[english]{babel}
\usepackage{graphicx}
\usepackage{braket}
\usepackage{simpler-wick}
\usepackage{subcaption}
\usepackage{verbatim}
\usepackage{multirow}
\usepackage{amsmath, amssymb, amsthm, amsfonts}
\usepackage{bm}
\usepackage{mathrsfs}
\usepackage{soul}
\usepackage{hyperref}
\usepackage{natbib}
\usepackage{float}
\usepackage{mathtools}
\usepackage{pgfplots}
\usepackage{siunitx}
\usepackage{slashed}
\usepackage{amsthm}
\usepackage{amssymb}
\usepackage{physics}	
\usepackage{graphicx} 
\usepackage{epstopdf}
\usepackage{bbold}
\usepackage{wasysym}
\usepackage[ampersand]{easylist}

\newtheorem{theorem}{Theorem}

\theoremstyle{definition}

\theoremstyle{remark}

\usepackage{stmaryrd}
\usepackage{simpler-wick}

\def\be{\begin{equation}}
\def\ee{\end{equation}}

\global\long\def\mA{\mathcal{A}}%
 
\global\long\def\mB{\mathcal{B}}%

\global\long\def\mF{\mathcal{F}}%

\global\long\def\mH{\mathcal{H}}%

\global\long\def\mJ{\mathcal{J}}%

\global\long\def\e{\epsilon}%
 
\global\long\def\ra{\rightarrow}%

\global\long\def\avg#1{\left\langle #1\right\rangle }%

\global\long\def\f#1#2{\frac{#1}{#2}}%

\global\long\def\t{\theta}%

\global\long\def\b{\beta}%

\global\long\def\r{\rho}%
 
\global\long\def\d{\delta}%
 
\global\long\def\Tr{\text{Tr}}%
 
\global\long\def\tr{\text{tr}}%

\global\long\def\ket#1{\left|#1\right\rangle }%

\global\long\def\w{\omega}%

\global\long\def\O{\Omega}%
 
\global\long\def\S{\Sigma}%

\global\long\def\sgn{\text{sgn}}%
\global\long\def\diag{\text{diag}}%
\global\long\def\lam{\lambda}%
\global\long\def\i{\text{i}}%

\title{Hybrid Chords and Type-III Algebras}
\author{Xuchen Cao}
\affiliation[]{Department of Physics, University of Kentucky}
\emailAdd{xuchencao@uky.edu}

\abstract{We study the double-scaling (DS) limit of a Sachdev-Ye-Kitaev (SYK) model where Gaussian random coupling constants are replaced by non-commutative fermionic fields. Upon projecting these fermions to a quasi-free state, the resulting chord diagrammatic rule contains directed \emph{hybrid chords} constructed from contractions between boundary operators of different types. We show that the presence of hybrid chords breaks the tracial property of the vacuum state, and furthermore changes the von Neumann type of the boundary algebra to type-III. The chord diagrams are then interpreted as single-sided blackholes entangled with Hawking radiation, and we prove that the type of the boundary algebra is determined by the respective entanglement spectrum, which can be seen as an algebraic manifestation of the entanglement wedge reconstruction. In addition to algebraic analysis, we also demonstrate that $n$-point correlation functions in this model can be computed in a closed form, which involves up to $2n$-point functions in the ordinary DSSYK model. We compute one and two-point functions both in the double-scaling limit and in the finite-$q$ regime, and show that they agree qualitatively. 
}

\begin{document}

\maketitle

\section{Introduction}

There have been extensive studies of the Sachdev-Ye-Kitaev (SYK) model since it was first proposed as a model for spin glass~\cite{Sachdev:1992fk,Sachdev:2010um,kitaev2015simple,Almheiri:2014cka,Polchinski:2016xgd,Jensen:2016pah,Maldacena:2016upp,Maldacena:2016hyu} due to its tractability in the large $N$ limit and resemblance to dynamics of gravity on $\text{AdS}_2$ spacetime. SYK models are specified by three independent parameters, the total number of Majorana fermions $N$, the locality of the Hamiltonian $p$, that is the number of fermions coupled by the Hamiltonian, and the dimensionless coupling $\beta J$. One particularly interesting limit is the so-called double scaling (DS) limit, where $\frac{p^2}{N}$ is held fixed while $N\ra \infty$. It has been shown that in this limit the model can be solved by the so-called chord diagram technique~\cite{Berkooz:2018qkz,Berkooz:2018jqr,Berkooz:2020xne,Berkooz:2020uly,Berkooz:2020fvm,Berkooz:2024lgq}, where quantities such as partition functions and matter correlators can be calculated in a closed form. One remarkable observation is that the summation over chord diagrams adopts the interpretation as gravitational path integrals over discrete bulk geometries, which can be shown to reduce to AdS$_2$ upon taking the so-called triple-scaling limit~\cite{Berkooz:2018jqr,Lin:2022rbf,Lin:2023trc,Berkooz:2022mfk}. This somewhat implies that we can treat these discrete bulk geometries as a UV completion of of JT gravity coupled to matter, and we will take this point of view in this paper. On the other hand, it has been proposed that the DSSYK model itself is dual to the bulk sine-dilaton gravity theory~\cite{Blommaert:2023opb,Blommaert:2023wad,Blommaert:2024ymv,Blommaert:2025avl,Blommaert:2025eps}, so we expect our results to have implications in studying the algebraic structures of sine-dilaton gravity.

In the past few years people started to adopt the view that it could be beneficial to reformulate quantum gravity with the language of operator algebras, which is a natural way to study the emergence of the spacetime itself without pre-assuming it~\cite{Leutheusser:2021qhd,Leutheusser:2021frk,Witten:2021unn,Leutheusser:2022bgi,Chandrasekaran:2022eqq,Gesteau:2024rpt,Engelhardt:2023xer,Engelhardt:2025bxy,Liu:2025cml,Kudler-Flam:2025cki,Cao:2025els,Kudler-Flam:2026nzz,Liu:2026fnd,Chandrasekaran:2022cip,Chandrasekaran:2026uzk,Klinger:2025tvg,Klinger:2026kqj,Klinger:2026dhz,Klinger:2026tws}. Typically, the subregion-subalgebra duality~\cite{Leutheusser:2022bgi} allows for the generalization of the notion of subregions into the case where the spacetime is strongly fluctuating or not well defined by identifying subregions with subalgebras. Specifically, in JT gravity with two asymptotically AdS boundaries the the boundary algebras has been shown to be factors of von Neumann type II$_\infty$~\cite{Penington:2023dql,Kolchmeyer:2023gwa,Penington:2024sum}, while type III$_1$ algebra takes place upon taking the continuum limit~\cite{Gao:2024gky}. On the other hand, boundary algebras can also be defined in the DSSYK model, and they are proved to be von Neumann factors of type II$_1$~\cite{Lin:2022rbf,Xu:2024hoc}, which could be understood as the reminiscent of the type II$_\infty$ boundary algebras in JT gravity. Boundary algebras in one-sided geometries in DSSYK models have also been studied in~\cite{Cao:2025pir,Rajgadia:2026ask}, where they are found to be either type II$_1$ or type I, depending on the context. It is worth mentioning that these algebras have been studied extensively in mathematical literature as well, under the name of q-deformed Gaussians~\cite{bozejko1991example,speicher1993generalized,Bozejko1994,bozejko1997q,Ricard2003FactorialityOQ,bozejko2017fock,skalski2018remarks}.  

In this work we will demonstrate another possibility. We study the double-scaling limit of an analog of the Yukawa-SYK model~\cite{Esterlis:2019ola,Wang:2019bpd, hauck2020eliashberg,Wang:2020dtj,Pan:2020mqy,Classen:2021vyp,Davis:2022iqi,Choi:2021hvi,Esterlis:2025lud,Fu:2016vas,Marcus:2018tsr,Biggs:2023mfn}, where the traditional Gaussian coupling constants are replaced by non-commutative fermionic fields which lives in an auxiliary system that we call the bath. Instead of turning on full dynamics for fields in the bath, we project them to a given quasi-free state. We prove that upon taking the double-scaling limit, a generic quasi-free state induces \emph{hybrid chords}, which connects boundary operators of different types. These hybrid chords are directed, similar to the cases of charged or supersymmetric SYK models studied in~\cite{Berkooz:2020xne,Boruch:2023bte,Berkooz:2020uly,Narayan:2023wlk}. Furthermore, hybrid chords carries (imaginary) weights with a sign specified by their directions. The presence of directed chords breaks the cyclicity of the vacuum state. It turns out that directed chords with weights can be exactly described by the mathematical framework named q-Araki Woods factors~\cite{hiai2003q,nou2006asymptotic,bikram2017generator,bikram2022commutants,bikram2023factoriality,bikram2023mixed,kumar2023full,kumar2023conjugate,kumar2024fullness,houdayer2020connes,ding2026structural}. Specifically, it can be shown that boundary algebras in the presence of hybrid chords are generally factors of type III: either III$_\lam$ or III$_1$, depending on the details of the quasi-free state we choose. Therefore, the breakdown of cyclicity is essential in the sense that it is impossible to find another state for the algebra which restores the cyclicity, in contrast to the case in~\cite{Cao:2025pir}, where the breakdown of cyclicity is only prima facie. Another way to understand the types of the boundary algebra is to view our DSSYK model as being coupled to an Araki-Woods chain~\cite{araki1968classification}, and it turns out that the type of the boundary algebra can be interpreted as being inherited from the Araki-Woods chains to which the model couples, which we dub as \emph{type inheritance}. The absence of cyclicity implies that these chord diagrams should be interpreted as one-sided geometries, and we propose that they can be viewed as discrete single-sided blackholes entangled with Hawking radiation in the interior, which is similar to the replica wormholes studied in~\cite{Penington:2019kki}. Furthermore, we show that the type of the boundary algebra is fixed by the respective entanglement spectrum. In addition to the analysis of algebraic structures, we also computed correlation functions for the model, and it can be shown that $n$-point functions can be computed in closed forms in terms of up to $2n$-point functions in the ordinary DSSYK model, and we included one and two-point functions as examples. In contrast to the ordinary DSSYK model, one-point functions become non-trivial due to the contraction between matter and gravity operators. On the other hand, two-point functions in this model turn out to contain corrections from four-point functions in the ordinary DSSYK model. The same computation are also done in the limit where $q\sim O(1)$ using traditional $G\Sigma$ collective field theories, which agrees qualitatively with results in the double-scaling limit.     

This article is organized as follows: in Section~\ref{section:2} we give a brief introduction to the DSSYK model, with an emphasis on chord diagrammatics and q-deformed Gaussians. In Section~\ref{section:3} we introduce the double-scaling limit of a fermionic analog of the Yukawa-SYK model coupled to a fermion bath. We show that by projecting bath fermions to a quasi-free state, the resulting chord diagrammatic rules generally contain directed \emph{hybrid chords} connecting boundary operators of different types. These chord diagrams are then interpreted as single-sided blackholes coupling to Hawking radiation. In Section~\ref{section:4} we provide an analytical computation of one and two-point correlation functions in the presence of hybrid chords. Specifically, we show that $n$-point functions with hybrid chords can always be expressed in terms of up to $2n$-point functions in the ordinary DSSYK model. We also repeat the computation using $G\S$ collective fields in the regime where $q\sim O(1)$ and demonstrate that they agree with double-scaling limit results qualitatively. In Section~\ref{section:5} we analyze the boundary algebra $\mA_R$ and show that depending on the choice of the quasi-free state of the bath fermions, the algebra could be either type II$_1$, type III$_\lam$ or more generally, type III$_1$. Furthermore, we show that the type of the boundary algebra can be seen as being inherited from an Araki-Woods factor to which it couples, which can be understood in terms of entanglement wedge reconstruction. Finally in Section~\ref{section:6} we include some discussion and propose possible future works.

\section{Double Scaled SYK Model and q-Gaussians}
\label{section:2}
\subsection{Double Scaled Limit and Chord Diagrams}
\begin{figure}[t]
    \centering
    \begin{subfigure}[b]{0.3\textwidth}
        \centering
        \includegraphics[width=\textwidth]{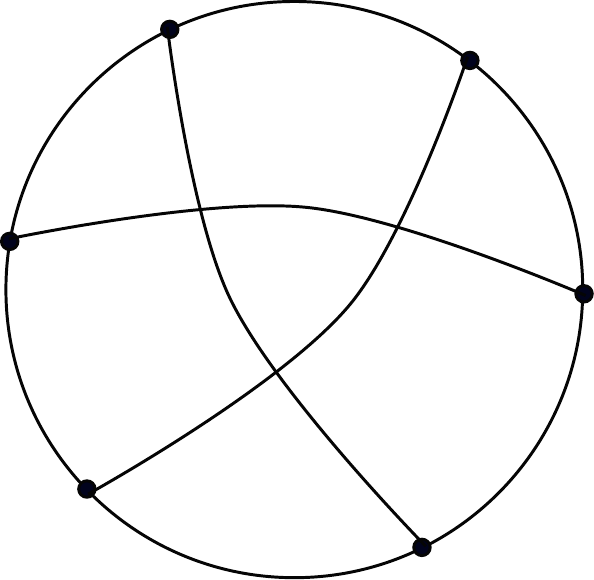}
        \label{1_py_1}
    \end{subfigure}
    \hfill
    \begin{subfigure}[b]{0.3\textwidth}
        \centering
        \includegraphics[width=\textwidth]{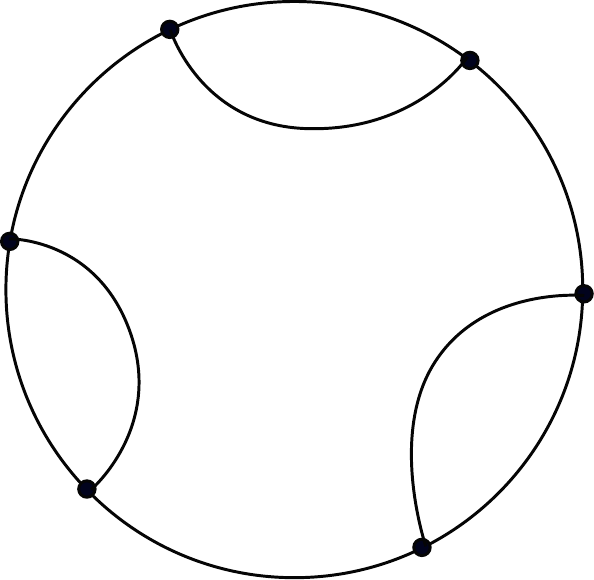}
        \label{1_pt_2}
    \end{subfigure}
    \hfill
    \begin{subfigure}[b]{0.3\textwidth}
        \centering
        \includegraphics[width=\textwidth]{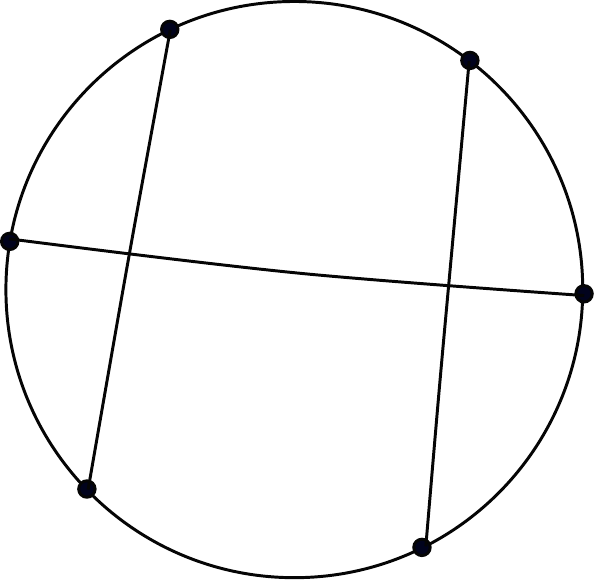}
        \label{1_pt_2}
    \end{subfigure}
    \caption{Examples of chord diagrams representing $\avg{\tr(H^6)}$.}
    \label{fig:chord_digrams}
\end{figure}

In this section we briefly review the ordinary double scaled SYK (DSSYK) model and the algebra of q-Gaussian variables, acquainted readers can safely skip this section and proceed to section~\ref{section:3}. The SYK model is a model consisting of $N$ Majorana fermions $\psi_i$, where $N$ is an even number, and the Hamiltonian is given by
\begin{equation}
    H=\i^\frac{p}{2}\sum_{i_1<i_2\ldots <i_p} J_{i_1i_2\ldots i_p}\psi_{i_1}\psi_{i_2}\ldots \psi_{i_p},\quad \{\psi_i,\psi_j\}=2\d _{ij}
\end{equation}
where $p$ is even and $J_{i_1i_2\ldots i_p}$ are Gaussian random variables with the following distribution
\begin{equation}
    \avg{J_{i_1i_2\ldots i_p}J_{i_1'i_2'\ldots i_p'}}=\binom{N}{p}^{-1}\mathcal J^2\delta_{i_1i_1'}\ldots \delta_{i_pi_p'} 
\end{equation} 
here $\avg{\ldots}$ denotes the ensemble average, and we will loosen the Gaussianity assumption and set $J_{i_1i_2\ldots i_p}$ to be general dynamical variables in later sections. Throughout this paper we will be mostly be interested in the double-scaling limit, where we take the $N\ra\infty$ limit while keeping fixed the following ratio:
\begin{equation}
    \lambda=\frac{2p^2}{N}
\end{equation}
The double scaled limit is exactly solvable by leveraging the combinatorial mathematical technique known as chord diagrams~\cite{Berkooz:2018qkz,Berkooz:2018jqr,Berkooz:2020xne,Berkooz:2020uly,Berkooz:2020fvm,Berkooz:2024lgq}. Specifically, the averaged moment $\avg{\tr{(H^{2k})}}$ can be calculated as follows\footnote{Note that Gaussianity of $J$'s guarantees that $\avg{\tr(H^{2k+1})}\equiv 0$.}: draw $2k$ points on a circle, and connect them in pairs with arcs called \emph{chords}, and diagrams formed in this way are called \emph{chord diagrams}. Each chord diagram has a number of crossings, and the value of the diagram is given by $q^{\#\text{crossings}}$, where 
\begin{equation}
    q\equiv e^{-\lam}
\end{equation}
the moment is then given by summing over all chord diagrams:
\begin{equation}
    \avg{\tr{(H^{2k})}}=\sum_{\text{chord diagrams}} q^{\#\text{crossings}}
\end{equation}
Figure~\ref{fig:chord_digrams} shows some examples of chord diagrams with $k=3$. 
With these moments we can calculate general quantities such as partition functions $\avg{\tr(e^{-\b H})}$.

Besides Hamiltonian, we can introduce matter operators, which are random operators of the same structure as the Hamiltonian. One example is the following operator
\begin{equation}
    M=\i^\frac{p'}{2}\sum_{i_1<i_2\ldots <i_{p'}} J'_{i_1i_2\ldots i_{p'}}\psi_{i_1}\psi_{i_2}\ldots \psi_{i_{p'}} \label{eq:2.5}
\end{equation}
where $J'_{i_1i_2\ldots i_{p'}}$ are again Gaussian random variables with 
\begin{equation}
    \avg{J'_{i_1i_2\ldots i_{p'}}J'_{i_1'i_2'\ldots i_{p'}'}}=\binom{N}{p'}^{-1}(\mathcal {J}')^2\delta_{i_1i_1'}\ldots \delta_{i_{p'}i_{p'}'}
\end{equation}
and are uncorrelated with $J_{i_1i_2\ldots i_p}$, which is a condition to be lifted later. In the presence of matter, we can compute general moments such as $\avg{\tr(H^{k_1}M^{k_2}H^{k_2}M^{k_3}\cdots)}$. The diagrammatic rule is that we draw the given sequence of points on a circle, where we represent different operator insertions with different `flavors' or `colors' of points. Thus we have $k_1$ $H$ points followed by $k_2$ $M$ points and so on. Then we connect them in pairs with the rule that only points with same colors can be connected, each such multi-chord diagram is assigned with a value which is determined by the number of different types of crossings, namely for each $HH$, $MM$ and $HM$ crossing we have respective crossing factors 
\begin{align} 
q\equiv e^{-\lambda_{HH}},\quad q_{m}\equiv e^{-\lambda_{MM}},\quad r\equiv e^{-\lambda_{HM}} \label{2.7}
\end{align}
where 
\begin{equation}
    \lambda_{HH}=\frac{2p^2}{N},\quad \lambda_{MM}=\frac{2p'^2}{N},\quad \lambda_{HM}=\frac{2pp'}{N}
\end{equation}
The averaged moment is still given by summing over all chord diagrams. 
\begin{figure}[t]
    \centering
    \begin{subfigure}[b]{0.4\textwidth}
        \centering
        \includegraphics[width=\textwidth]{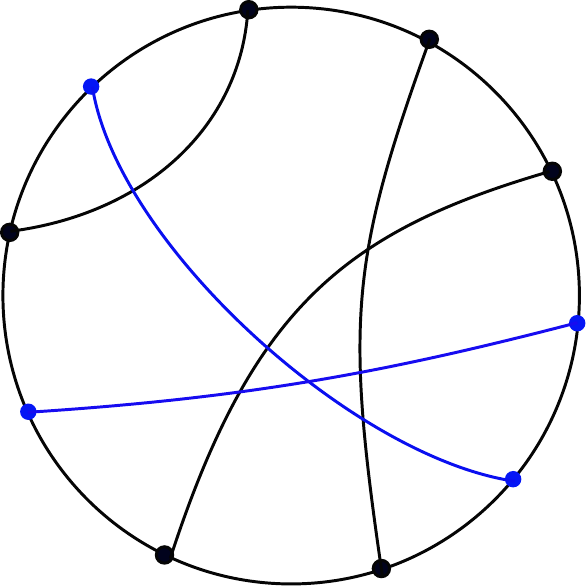}
        \label{1_py_1}
    \end{subfigure}
    \hspace{40pt}
    \begin{subfigure}[b]{0.4\textwidth}
        \centering
        \includegraphics[width=\textwidth]{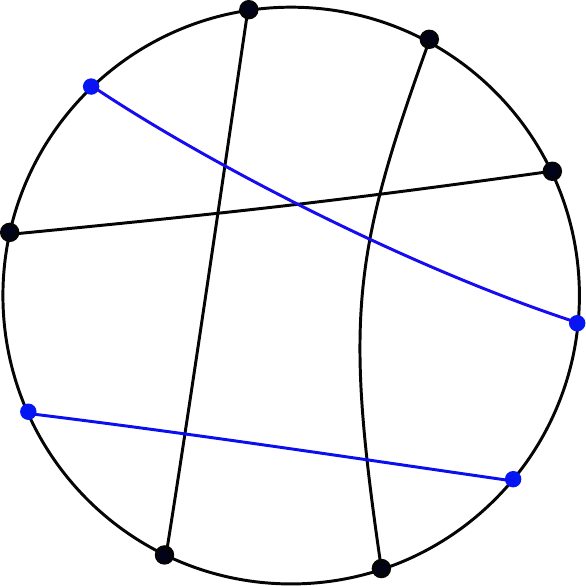}
        \label{1_pt_2}
    \end{subfigure}
    \caption{Examples of chord diagrams with matter representing $\avg{\tr(H^3MHMH^2M^2)}$. Matter chords are plotted in blue.}
    \label{fig:chord_digrams_matter}
\end{figure}
Figure~\ref{fig:chord_digrams_matter} shows some examples of chord diagrams with matter. We can add more matter operators at the price of introducing more crossing factors, which can be described by a symmetric matrix denoted as $Q_{ij}$, in the above example we have
\begin{equation}
    Q=\begin{pmatrix}
        q & r \\
        r & q_m
    \end{pmatrix}
\end{equation}
There could be in principle a countable infinite number of different matter operators. Chords corresponding to the Hamiltonian $H$ are sometimes called gravity chords, as their number is a discrete analog of distance in spacetimes, while other chords are usually referred to as matter chords, which can be interpreted as trajectories of matter particles traveling in the background spacetime~\cite{Lin:2022rbf}, we will use these names interchangeably throughout the paper. It should be pointed out that mathematically gravity and matter chords are treated on equal footing, and the difference purely comes from picking a special operator as the Hamiltonian.

\subsection{Solving DSSYK: q-Deformed Gaussians}
The standard way to solve the enumeration problem of chord diagrams is to introduce an auxiliary Hilbert space known as the q-Fock space in mathematical literature~\cite{Berkooz:2018jqr,Berkooz:2018qkz}.
\begin{figure}[t]
    \centering
    \begin{subfigure}[b]{0.35\textwidth}
        \centering
        \includegraphics[width=\textwidth]{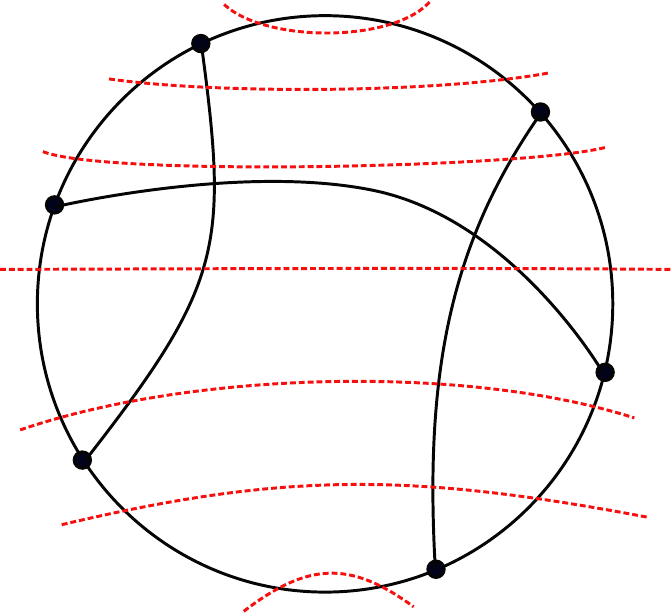}
        \label{1_py_1}
    \end{subfigure}
    \caption{Slicing a chord diagram with states defined on slices, which are specified by the numbers and flavors of chords.}
    \label{fig:slicing_chord_diagrams}
\end{figure}
The idea is that each chord diagram can be sliced open as shown in Figure~\ref{fig:slicing_chord_diagrams}, the auxiliary Hilbert space $\mH$ then lives on the slices. States in $\mH$ can be labeled by sequences of chords intersected by the slice, which are of the form $\ket{s_1s_2\ldots s_n}$, where each $s_i$ denotes a chord flavor. In the one-chord case the labeling can be reduced to a single number counting the total number of chords. Insertions of $H$ and $M$ operators on the circle can now be treated as transition matrices, which either creates a new chord, or annihilates an existing chord. Notice that in general the annihilated chord crosses other existing chords before getting annihilated on the boundary. Therefore, annihilation operators not only removes chords from the state, but also multiplies the resulting state with factors coming from these crossings.

\begin{figure}[h]
    \centering
    \begin{subfigure}[b]{0.25\textwidth}
        \centering
        \includegraphics[width=\textwidth]{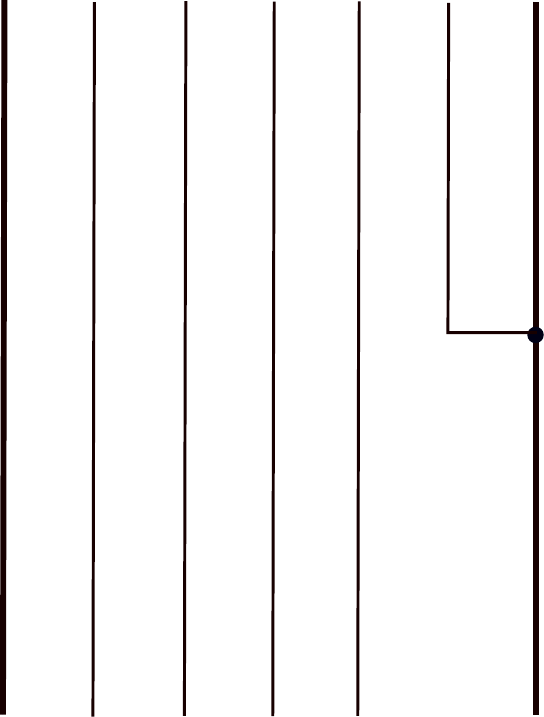}
        \label{creation}
    \end{subfigure}
    \hspace{40pt}
    \begin{subfigure}[b]{0.25\textwidth}
        \centering
        \includegraphics[width=\textwidth]{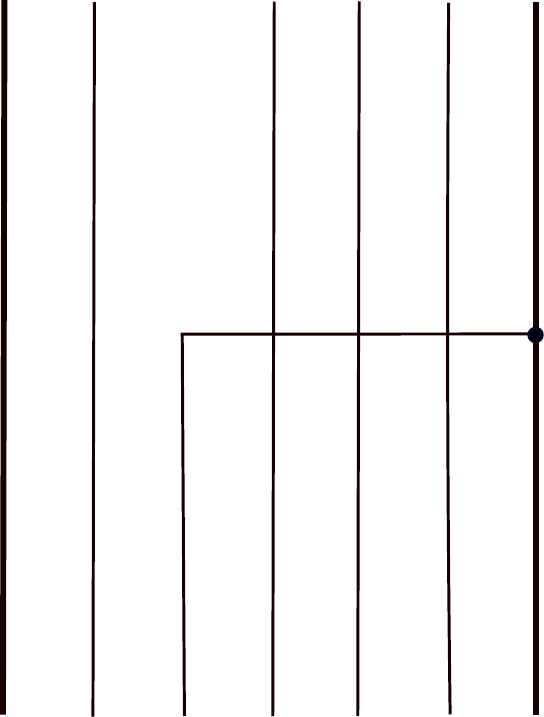}
        \label{annihilation}
    \end{subfigure}
    \caption{Diagrammatic representations of creation and annihilation operators. In the left panel $a^\dagger$ inserts a chord to the right of all existing ones, while in the right panel $a$ annihilates an existing chord, producing extra crossings.}
    \label{fig:creation_annihilation}
\end{figure}

\begin{figure}[h]
    \centering
    \begin{subfigure}[b]{0.3\textwidth}
        \centering
        \includegraphics[width=\textwidth]{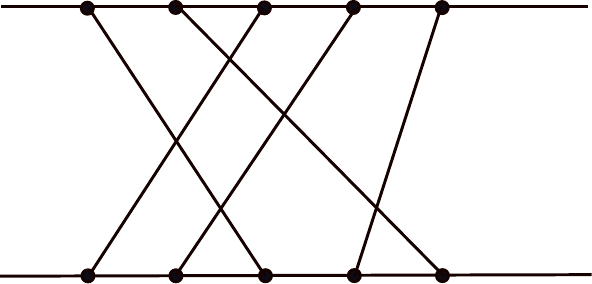}
        \label{1_py_1}
    \end{subfigure}
    \hspace{40pt}
    \begin{subfigure}[b]{0.3\textwidth}
        \centering
        \includegraphics[width=\textwidth]{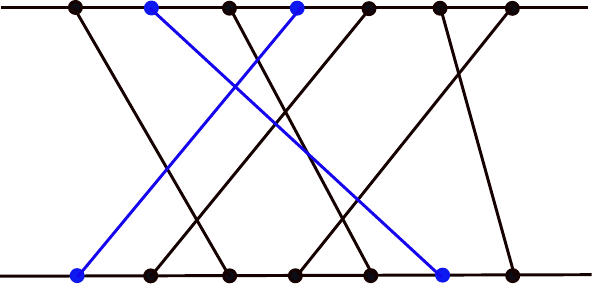}
        \label{1_pt_2}
    \end{subfigure}
    \caption{Examples of diagrams for inner products between chord states. The left panel contributes to the inner product $\braket{00000}{00000}$, while the right panel contributes to the inner product $\braket{0101000}{1000010}$. Notice that for the inner product to be non-vanishing, the number of chords of each flavor has to be the same for the two states.}
    \label{fig:inner_products}
\end{figure}

To make the above discussion precise, we introduce the q-deformed creation and annihilation operators as follows
\begin{align}
    a_R^\dagger(s)\ket{s_1s_2\ldots s_n}&=\ket{s_1s_2\ldots s_n s}\nonumber\\
    a_R(s)\ket{s_1s_2\ldots s_n}&=\sum_i \delta_{s_i s} \prod_{j>i} Q_{ij}\ket{s_1s_2\ldots \hat {s}_i\ldots s_n}
    \label{q_operators}
\end{align}
This can be diagrammatically represented as in Figure~\ref{fig:creation_annihilation}.
Here we write the subscript $R$ since we create and annihilate chords from the right. Similarly we can define left creation and annihilation operators. Inner products between states are defined as 
\begin{equation}
    \braket{s_1s_2\ldots s_n}{s_1's_2'\ldots s_n'}=
    \sum_{\pi} \prod_{a\leq b}Q_{ab}^{n^\pi_{ab}} \delta_{s_1 s'_{\pi(1)}}\delta_{s_2 s'_{\pi(2)}}\ldots \delta_{s_n s'_{\pi(n)}}
\end{equation}
where the sum is over all permutations of $n$ elements, and $n^\pi_{ab}$ counts the number of inversions between chords of flavors $a$ and $b$. This inner product has a clear geometric meaning, we are summing over all diagrams of the form shown in Figure~\ref{fig:inner_products}, and as before only points of same colors can be contracted, and the value of each diagram is evaluated by counting the numbers of different crossings. 
It can be shown that this inner product is non-degenerate as long as $|Q_{ij}|<1$, Also, $a_R(s)$ and $a_R^\dagger(s)$ are indeed conjugate to each other with respect to this inner product. We then define
\begin{equation}
    G_R(s)=a_R^\dagger(s)+a_R(s)
\end{equation}
which are called q-deformed Gaussian variables, or simply q-Gaussians, which have been studied extensively in mathematical literature~\cite{bozejko1991example,speicher1993generalized,Bozejko1994,bozejko1997q,Ricard2003FactorialityOQ,bozejko2017fock,skalski2018remarks}. In our previous two-chord example, we have
\begin{align}
    H&=a_{R,0}+a^\dagger_{R,0}\nonumber\\
    M&=a_{R,1}+a^\dagger_{R,1}
\end{align}
where we have used $0/1$ for gravity/matter chords. Summing over all chord diagrams for fixed boundary insertions can be now recasted as evaluating matrix elements of the form
\begin{equation}
    \mel{\omega}{H^{k_1}M^{k_2}H^{k_2}M^{k_3}\cdots}{\omega}
\end{equation}
where $\ket{\omega}$ is the vacuum state with no chords\footnote{Notice that here the vacuum state is not defined as the lowest energy state of the Hamiltonian $H$.}. 

To evaluate these matrix elements the first step is to diagonalize the Hamiltonian $H$, which has been studied in~\cite{Berkooz:2018jqr,Berkooz:2018qkz}. $H$ can be diagonalized by the following $q$-Hermite polynomials:
\be 
H\ket{\t}=E(\t)\ket{\t},\quad \ket{\t}=\sum_{n=0}^\infty \f{(1-q)^{n/2}}{(q;q)_n}H_n(\cos \t|q) \ket{n} \label{2.14}
\ee
with eigenvalues 
\be 
E(\t)=\f{2\cos \t}{\sqrt{1-q}},\quad \t\in[0,\pi] \label{2.16}
\ee
The $q$-Hermite polynomials are defined recursively as 
\be 
 2xH_n(x|q)=H_{n+1}(x|q)+(1-q^n)H_{n-1}(x|q),\quad H_0(x|q)=1,\quad H_{-1}(x|q)=0
\ee
and satisfy the following orthogonality relation 
\begin{align}
\int_{0}^{\pi}\f{d\t}{2\pi}\f{(e^{2\i\t},e^{-2\i\t},q;q)_{\infty}}{(q;q)_{n}}H_{m}(\cos\t|q)H_{n}(\cos\t|q) & =\d_{nm}
\end{align}
where eigenstates $\ket{\t}$ are normalized as
\be 
\avg{\t|\t'}=\f{2\pi }{\r(\t)}\d(\t-\t'),\quad \r(\t)\equiv (e^{2\i\t},e^{-2\i\t},q;q)_{\infty}
\ee
The diagonalization technique above, together with other combinatorial tricks, allows us to calculate general correlation functions involving an arbitrary number of $M$ insertions, which we will apply in later sections of the paper.

Now we could define the von Neumann algebra of boundary variables\footnote{For a quick introduction of von Neumann algebras readers can refer to~\cite{Sorce:2023fdx}, more complete treatments can be found in standard textbooks such as~\cite{takesaki2001theory,takesaki2003theory}}, the algebra we will be interested in is the right boundary algebra
\begin{equation}
    \mA_R=\{G_{R}(s)\}''
\end{equation}
which is obtained by taking the weak closure, or equivalently the double commutant, of the algebra generated by all polynomials of $G_R(s)$. Similarly we can define the left boundary algebra $\mA_L$. These algebras should be interpreted as algebras of physical observables on the left and right boundaries, which has been studied extensively in ~\cite{Lin:2022rbf,Lin:2023trc,Xu:2024hoc}. By asking how `large' these algebras are within $\mB(\mH)$, the algebra of all bounded operators on the bulk Hilbert space $\mH$, we can understand how much information about the bulk can be reconstructed from each boundary. Here we list some well-known results about $\mA_{L/R}$. Firstly these algebras are factors, which means that they do not contain elements which commutes with the whole algebra, except the identity. Also, $\mA_L$ and $\mA_R$ are commutants of each other\footnote{The commutant of an algebra $\mA$ is the algebra of all bounded operators which commute with every element in $\mA$.}, that is we have $\mA_L'=\mA_R$, $\mA_L=\mA'_R$. Together with the factoriality above we have
\be
\mathcal A_L\vee \mathcal A_R\equiv (\mA_L\cup \mA_R)''=\mathcal B(\mH)
\ee
which means that the union of left and right boundary algebras are in fact the whole bulk algebra $\mB(\mH)$, telling us that the bulk can be fully reconstructed if we have access to both boundaries. Finally, it has been proved that $\mA_{L,R}$ are type II$_1$ von Neumann factors, which means that they do not act on factorized subspaces of $\mH$, but we can nevertheless define tracial states and entropies on them, and furthermore the trace of the unit element is finite, and can be normalized to $1$. In fact, this tracial state is just the vacuum state $\ket{\omega}$. Since $\mel{\omega}{\ldots}{\omega}$ where $\ldots$ is an arbitrary polynomial of $G(s)$ can be evaluated by summing over chord diagrams, the cyclicity of the chord diagrams ensures the cyclicity of the trace. Another way to view these type II$_1$ algebras is to interpret them as the discrete analog of the type II$_\infty$ boundary algebras in JT gravity coupled to matter~\cite{Penington:2023dql,Kolchmeyer:2023gwa,Penington:2024sum}, since JT gravity can be obtained by taking appropriate limits in DSSYK model~\cite{Lin:2022rbf}.   

In the discussion above we have assumed that chords with different flavors are orthogonal to each other. One way to state this is to introduce a real Hilbert space $\mH_{flavor}$, which is the flavor Hilbert space or the single-chord Hilbert space, whose states $|s_i]$ denotes possible flavors of a single chord. Here we write $|s]$ for states in the flavor space to avoid confusion with states in the $q$-Fock space. More generally, we can let annihilation operators annihilate chords of a different flavor, that is, instead of~\ref{q_operators} we define
\begin{align}\label{hybrid_a_and_a_dagger}
    a_R^\dagger(s)\ket{s_1s_2\ldots s_n}&=\ket{s_1s_2\ldots s_n s}\nonumber\\
    a_R(s)\ket{s_1s_2\ldots s_n}&=\sum_i [s|s_i] \prod_{j>i} Q_{ij}\ket{s_1s_2\ldots \hat {s}_i\ldots s_n}
\end{align}
and the inner product is also redefined to be 
\begin{equation}\label{hybrid_inner}
    \braket{s_1s_2\ldots s_n}{s_1's_2'\ldots s_n'}=
    \sum_{\pi} \prod_{a\leq b}Q_{ab}^{n^\pi_{ab}} [s_1|s'_{\pi(1)}][s_2|s'_{\pi(2)}]
    \ldots [s_n|s'_{\pi(n)}]
\end{equation}
The orthogonal chord case discussed above amounts to taking $[s_i|s_j]=\delta_{s_i s_j}$. Notice that this modified definition allows for \emph{hybrid chords}, which is a chord ending on two points with different flavors. Furthermore, these chords could be directed, since $[s_i|s_j]$ could be complex for $i\neq j$, thus $[s_i|s_j]\neq [s_j|s_i]$. As we will see later, the presence of directed chords destroys the tracial property of the vacuum state and changes the type of the boundary algebra. Now let us start with constructing a model which naturally contains hybrid chords.  

\section{Non-Commutative Coupling Constants and Hybrid Chords}
\label{section:3}
In this section we will discuss a class of generalized DSSYK models where the correlation functions are evaluated by summing chord diagrams containing hybrid chords discussed above. The key is to loosen the requirement that $J_{i_1i_2\ldots i_p}$ are independent Gaussian random variables. Instead we promote these variables to operators living in a `bath' system coupled to the SYK model, with the quantum state of the bath quasi-free, which means that its correlation functions satisfy Wick's theorem. As we will see, by carefully dialing the quasi-free state we can get chord diagrams with various hybrid chords.

In contrast to the ordinary DSSYK model, in our model the coupling is not an ordinary number, but instead a Majorana fermion. We have one such Majorana fermion for each term in the coupling, so the total number of these fermions is $\binom{N}{p}\sim N^p\gg N$, that is why we call the extra system a bath. This construction is similar to the ones considered in the case of Yukawa-SYK models and supersymmetric SYK models~\cite{Esterlis:2019ola,Wang:2019bpd, hauck2020eliashberg,Wang:2020dtj,Pan:2020mqy,Classen:2021vyp,Davis:2022iqi,Choi:2021hvi,Esterlis:2025lud,Fu:2016vas,Marcus:2018tsr,Biggs:2023mfn,Berkooz:2020xne,Boruch:2023bte}. It should be pointed out that our construction works for coupling to bosonic fields equally well with slight modifications, the reason we choose to couple to fermions is just for simplicity, as some formulas and statements becomes simpler in this case.

The coupling constant now takes the form
\begin{equation}
    J_{i_1i_2\ldots i_p}=J\chi_{i_1i_2\ldots i_p}
\end{equation}
where $J$ sets the scale of the coupling while $\chi_{i_1i_2\ldots i_p}$ are the fermion degrees of freedom, the Hamiltonian now takes the form
\begin{equation}
    H=i^{\f{p+1}{2}}J\sum_{i_1<i_2\ldots <i_p} \chi_{i_1i_2\ldots i_p}\psi_{i_1}\psi_{i_2}\ldots \psi_{i_p}
\end{equation}
where $J$ scales in the same way as in the ordinary DSSSK model
\begin{equation}\label{scaling}
    J=\binom{N}{p}^{-\f{1}{2}}\mathcal J
\end{equation}
In the following we will sometimes write $I=i_1i_2\ldots i_p$ for strings with $i_1<i_2\ldots i_p$, and $\Psi_I=\psi_{i_1}\psi_{i_2}\ldots \psi_{i_p}$ for simplicity. In order to get chord diagrammatics, we have to assign a state for the bath fermions denoted $\O_B$, which is in general mixed. In this paper we will always take $\O_{B}$ to be quasi-free states, which means that fermion correlators can be calculated by Wick's theorem.

The first example is the case where $\Omega_B$ is a tracial state. In this case the expectation value $\expval{\chi_{I_1}\chi_{I_2}\ldots \chi_{I_n}}=1$\footnote{Here we have normalized the trace such that $\Tr_\chi(\mathbb I)=1$.} if and only if the $I$'s are paired up, which is the same as in the ordinary DSSYK model~\cite{Berkooz:2018jqr}. Now we show that the moments of $H$ are still computed by chord diagrams, the only non-zero moments are
\begin{equation}
    \expval{\Tr_{\psi}(H^{2n})}_{\O_B}
\end{equation}
where the trace is only for $\psi$ fermions, we denote this by adding a subscript $\psi$ to the trace. Expanding these moments we get
\begin{equation}
    \expval{i^{(p+1)n}J^{2n}\sum_{I_1,I_2\ldots I_{2n}} \Tr_\psi(\chi_{I_1}\Psi_{I_1}\chi_{I_2}\Psi_{I_2}\ldots \chi_{I_{2n}}\Psi_{I_{2n}})}_{\O_B}
\end{equation}
Here we again need to bring the paired strings $\chi_{I_k}\Psi_{I_k}$ to neighboring positions where the $\psi$'s get canceled, and as in the ordinary case we can safely assume that all $I$ pairs are distinct since the correction from duplicated pairs are suppressed in the large $N$ limit. Exchanging two such strings $\chi_{I_i}\Psi_{I_i}$ and $\chi_{I_k}\Psi_{I_k}$ results in $(-)^{|I_i\cap I_j|}$, where $|I_i\cap I_j|$ is the number of fermions shared between the two strings, which has been proved to obey a Poisson distribution. Once the pairs are brought together, the $\psi$ fermions are canceled, with some simple algebra it is easy to see that this cancellation leaves a factor $(-)^{\frac{np(p+1)}{2}}$ (since we have $n$ pairs), which exactly cancels the $i^{n(p+1)}$ factor. Now we are left with the expectation value $\expval{\chi_{I_1}\chi_{I_1}\chi_{I_2}\chi_{I_2}\ldots \chi_{I_n}\chi_{I_n}}_{\O_B}$, which is $1$ in the case where we have a tracial $\O_B$. Thus we have shown that in this case the moments of $H$ are calculated in the same way as in the ordinary DSSYK model.

Now we move to the non-trivial case that we are interested in, consider the system where besides the Hamiltonian, we add a matter operator with the same structure and the same $p$ as $H$, which we denote as
\begin{equation}
    M=i^{\f{p+1}{2}}\tilde J\sum_{i_1<i_2\ldots <i_p} \tilde\chi_{i_1i_2\ldots i_p}\psi_{i_1}\psi_{i_2}\ldots \psi_{i_p}
\end{equation}
where $\tilde \chi$ is another set of fermions in the bath and $\tilde J$ is the coupling for $M$. Since the total number of $\chi$ and $\tilde \chi$ fermions are the same, we can pair them up in the following way to form Dirac fermions
\begin{align}
    c_I&=\frac{\chi_I+i\tilde\chi_I}{2}\nonumber\\
    c_I^\dagger&=\frac{\chi_I-i\tilde\chi_I}{2}
\end{align}
Notice that the fermion number operator can now be written as 
\begin{equation}
    \tilde\chi_I\chi_I=-i(1-2n_I)
\end{equation}
Now we construct chord diagrams with both $H$ and $M$ insertions. Again we trace the $\psi$ fermions. However, now we choose the following mixed state for the bath fermions
\begin{equation}
    \Omega_B=\otimes\rho_I
\end{equation}
where $\rho_I$ is a mixed state for Dirac fermion $c_I$ described by the following density matrix 
\begin{equation}
    \rho_I=\begin{pmatrix}
        p & 0 \\
        0 & 1-p
    \end{pmatrix}\equiv\begin{pmatrix}
        \lambda_1 & 0 \\
        0 & \lambda_0
    \end{pmatrix}
\end{equation}
where $p$ is the probability that $n_I=1$. The expectation value of $\chi_I\tilde\chi_I$ is then given by\footnote{In the following we will drop the subscript $\Omega_B$ in the expectation whenever there is no confusion.} 
\begin{equation}\label{mixed_fermion_correlator}
    \expval{\chi_I\tilde\chi_I}=-i(1-2p)\equiv -i\theta
\end{equation}
where we have defined $1-2p=\theta$ for later convenience. It is easy to verify that we still have $\expval{\chi_I\chi_{I'}}=\expval{\chi_I\tilde\chi_{I'}}=0$ whenever $I\neq I'$, and $\expval{\chi_I\chi_{I}}=\expval{\tilde \chi_I\tilde \chi_{I}}=1$. It is also easy to verify that $\Omega_B$ is quasi-free as fermion correlators still satisfy Wick's theorem. 

Another way to view this mixed state of bath fermions is through purification. We can introduce a doubled system which includes bath Dirac fermions $c_I$ and their copies $c'_I$. Now we take the following pure state of the doubled system
\begin{equation}\label{bath_fermion_state}
\ket{\Omega_B}=\otimes_I(\sqrt{\lam_0}\ket{0_I}\ket{0_I'}+\sqrt{\lam_1}\ket{1_I}\ket{1_I'})
\end{equation}
tracing out $c_I'$ fermions brings us back to the mixed state $\O_B$. In other words, we are coupling our DSSYK model to half of an infinite chain of non-maximally entangled fermions. This non-maximally entangled chain is important in the construction of the so-called Araki-Woods factors~\cite{araki1968classification,Witten:2018zxz}, and their entanglement spectra determine the von Neumann type of the algebra consisting of bounded operators acting on the half-chain. We will come back to this point when we discuss the algebraic structures later in this paper.

Now we evaluate the expectation values of the form $\expval{\Tr_\psi (H^{k_1}M^{k_2}H^{k_2}\ldots H^{k_n})}_{\Omega_B}$. Expanding the operators we get 
\begin{equation}
    \expval{\Tr_\psi(\chi_{I_1}\Psi_{I_1}\chi_{I_2}\Psi_{I_2}\tilde \chi_{I_3}\Psi_{I_3}\ldots)}_{\Omega_B}
\end{equation}
where each monomial in the string is either $\chi_I\Psi_I$ or $\tilde \chi_I \Psi_{I}$. The correlation functions between $\chi$'s and $\tilde\chi$'s above still requires $I$'s to be paired. However, in this case the pair can consist of one $\chi$ and one $\tilde\chi$, which means that we can have chords connecting $H$ insertions to $M$ insertions. In the following we will call them \emph{hybrid chords}. Notice that since we are not using the tracial state for $\chi$ and $\tilde\chi$ fermions now, the state $\Omega_B\otimes Tr_\psi$ is no longer cyclic. This is clear by noticing that $\expval{\chi_I\tilde \chi_I}=-\expval{\tilde\chi_I\chi_I}$. Diagrammatically, this requires a specific point on the boundary circle of the chord diagram which labels the starting/ending point of the string, or equivalently the point at which $\Omega_B$ is inserted. As a result, hybrid chords are directed, since whether $\chi$ or $\tilde \chi$ comes first matters, and the two cases differ by a minus sign. In the case where $\chi$ appears first, the hybrid chord comes with a factor $-i\theta$ due to Equation~\ref{mixed_fermion_correlator}, while if $\tilde\chi$ comes first the factor is $i\theta$.

\begin{figure}[t]
    \centering
    \begin{subfigure}[b]{0.4\textwidth}
        \centering
        \includegraphics[width=\textwidth]{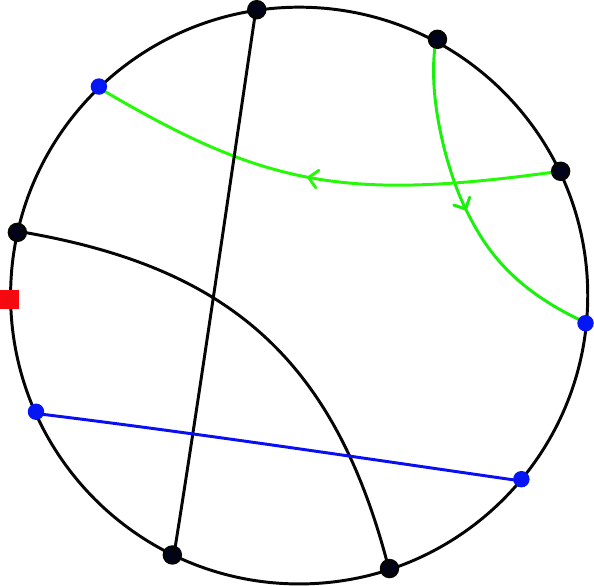}
        \label{1_py_1}
    \end{subfigure}
    \hspace{40pt}
    \begin{subfigure}[b]{0.4\textwidth}
        \centering
        \includegraphics[width=\textwidth]{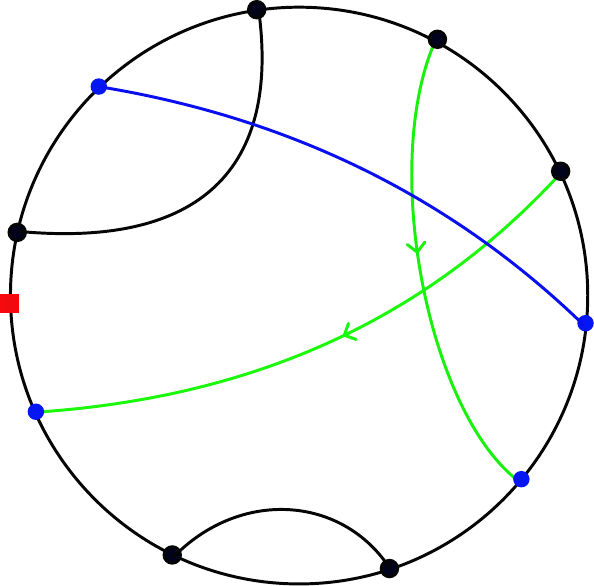}
        \label{1_pt_2}
    \end{subfigure}
    \caption{Examples of chord diagrams with hybrid chords. The projection to the bath fermion state is denoted as a red square on the thermal circle. Hybrid chords are plotted in green, with an arrow denoting their directions pointing from the $H$ insertion to the $M$ insertion.}
    \label{fig:hybrid_chord_diagram}
\end{figure}

\begin{figure}[h]
    \centering
    \begin{subfigure}[b]{0.4\textwidth}
        \centering
        \includegraphics[width=\textwidth]{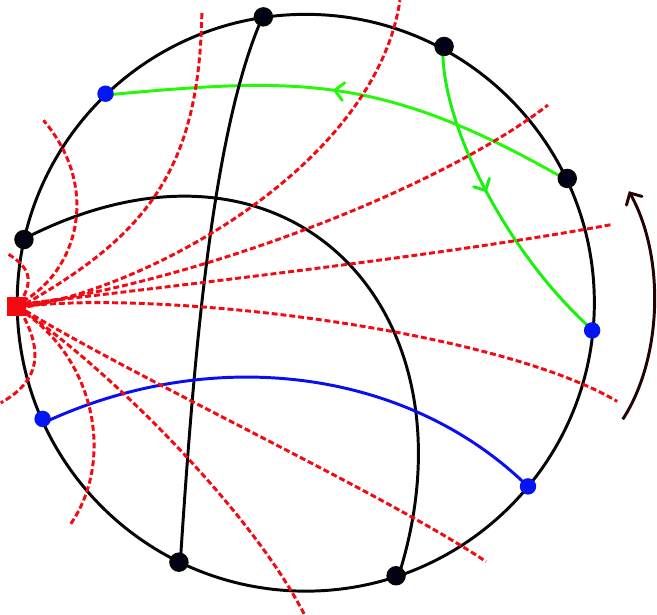}
        \label{1_py_1}
    \end{subfigure}
    \caption{Slicing a chord diagram with hybrid chords. Notice that all slices ends on the labeled point on the thermal circle. In the following we will interpret this as a one-sided geometry. The arrow denotes the direction of time. }
    \label{fig:slicing_hybrid_chord_diagrams}
\end{figure}

\begin{figure}[h]
    \centering
    \begin{subfigure}[b]{0.25\textwidth}
        \centering
        \includegraphics[width=\textwidth]{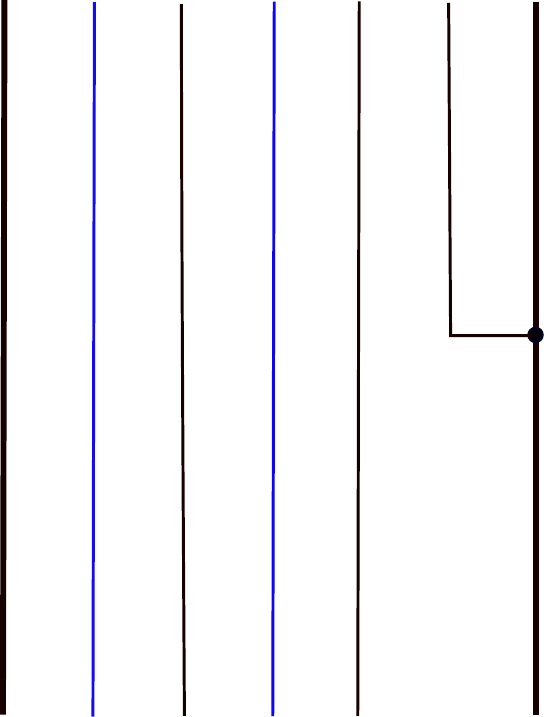}
        \label{creation_hybrid}
    \end{subfigure}
    \hfill
    \begin{subfigure}[b]{0.25\textwidth}
        \centering
        \includegraphics[width=\textwidth]{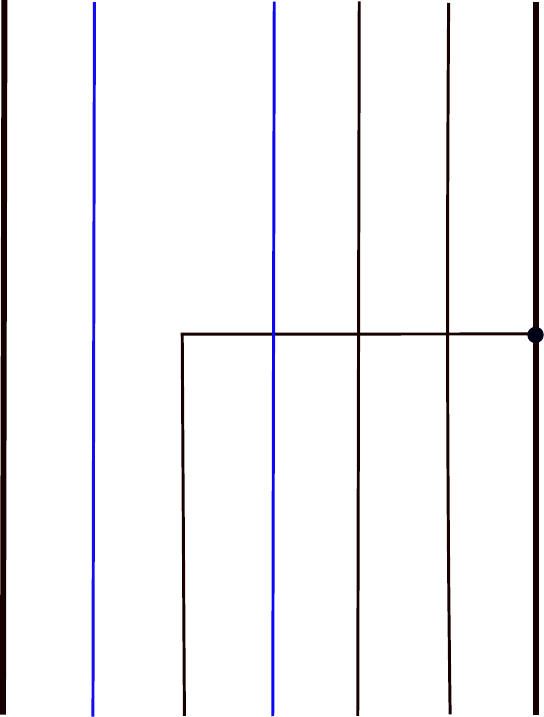}
        \label{annihilation_hybrid_gravity}
    \end{subfigure}
    \hfill
    \begin{subfigure}[b]{0.25\textwidth}
        \centering
        \includegraphics[width=\textwidth]{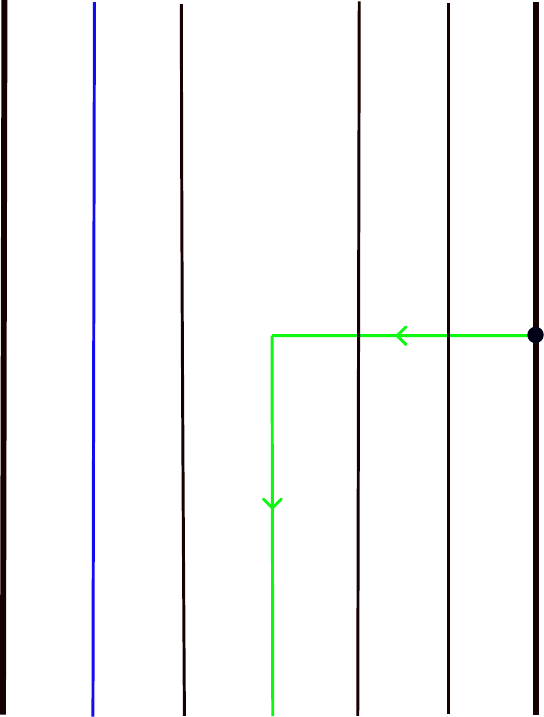}
        \label{annihilation_hybrid_matter}
    \end{subfigure}
    \caption{Visualization of a $H$ insertion in the hybrid chord. In the left panel $H$ creates a gravity chord, the in middle panel it annihilates a gravity chord in the same way as in the ordinary DSSYK model, while in the right panel it annihilates a matter chord, producing an extra factor $i\theta$. $M$ insertions work in the same way.}
    \label{fig:creation_annihilation_hybrid}
\end{figure}

With the discussion above, we have the following diagrammatic rules for calculating correlation functions of the form $\expval{\Tr_\psi (H^{k_1}M^{k_2}H^{k_2}\ldots H^{k_n})}_{\Omega_B}$:
\begin{itemize}
    \item Draw the string of insertions counter-clockwise on the boundary of a circle, with a specific point labeling the $\Omega_B$ insertion.
    \item Pair up the insertions and draw the chords with all hybrid chords included.
    \item Determine the direction of each hybrid chord by finding out whether respective $\chi$ or $\tilde \chi$ comes first, assign $\pm i\theta$ factors to them as discussed above.
    \item count the number of crossings and multiply the diagram by $q^{\#(\text{crossings})}$. 
\end{itemize}
See Figure~\ref{fig:hybrid_chord_diagram} for examples of chord diagrams in the presence of hybrid chords.
Now we rewrite sums of these chord diagrams in terms of transition amplitudes, and we immediately recognize that they are just q-deformed Gaussian with non-trivial inner products between chords of different flavors introduced in the end of Section~\ref{section:2}. We first slice the diagram as in Figure~\ref{fig:slicing_hybrid_chord_diagrams}.
As before, states live on slices and are labeled by strings such as $\ket{001010\ldots}$, where $0$ and $1$ again denote gravity and matter chords. Now the action of a $H$(or $M$) operator on the boundary does one of the three following things:
\begin{itemize}
    \item Create a new gravity(matter) chord from the boundary.
    \item Annihilate an existing gravity(matter) chord and multiply the state with crossing factors
    \item Annihilate an existing matter(gravity) chord and multiply the state with $i\theta$ ($-i\theta$), along with crossing factors
\end{itemize}
Figure~\ref{fig:creation_annihilation_hybrid} visualizes the three operations above.
In fact, these operators can be written exactly in terms of creation and annihilation operators in Equation~\ref{hybrid_a_and_a_dagger}. In this case we have a two-dimensional chord Hilbert space $\mH_{flavor}$ which is spanned by two basis vectors $|0]$ and $|1]$, with the inner product given by
\begin{align}\label{2_chord_hybrid_inner_product}
    [0|1]&=-[1,0]=i\theta\nonumber\\
    [0|0]&=[1|1]=1
\end{align}
and $Q_{ij}=q\delta_{ij}$. Now we can write 
\begin{align}
    H&=a_{0R}+a_{0R}^\dagger\nonumber\\
    M&=a_{1R}+a_{1R}^\dagger
\end{align}
which clearly reproduces the actions of $H$ and $M$ specified above.

\begin{figure}[h]
    \centering
    \begin{subfigure}[b]{0.4\textwidth}
        \centering
        \includegraphics[width=\textwidth]{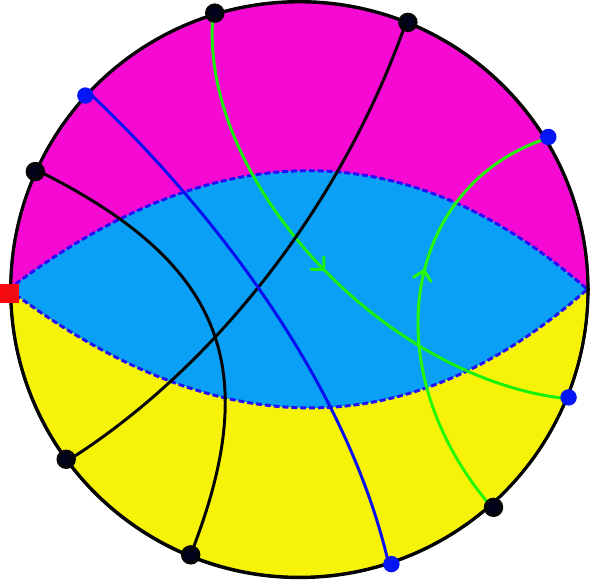}
        \label{1_py_1}
    \end{subfigure}
    \caption{Defining an inner product using hybrid chord diagrams. The upper (pink) and the lower (yellow) parts prepares two chord states living on the upper and the lower slices, while the middle (blue) part computes the inner product between them.}
    \label{fig:hybrid_inner_product}
\end{figure}

Our chord diagrammatic rule also defines an inner product in the same way as in~\cite{Lin:2022rbf}. To see this we cut our diagrams into three regions as shown in Figure\ref{fig:hybrid_inner_product}.
The slices are chosen in such a way that all crossings between chords connecting the top to the bottom lay in the middle region, while all other crossings lay in the top and the bottom regions. Now following~\cite{Lin:2022rbf}, we can interpret the top and the bottom regions as preparing states on the two slices and the middle region defines an inner product between them. It is easy to see that this reproduces the inner product as defined in Equation~\ref{hybrid_inner}.

\begin{figure}[h]
    \centering
    \begin{subfigure}[b]{0.4\textwidth}
        \centering
        \includegraphics[width=\textwidth]{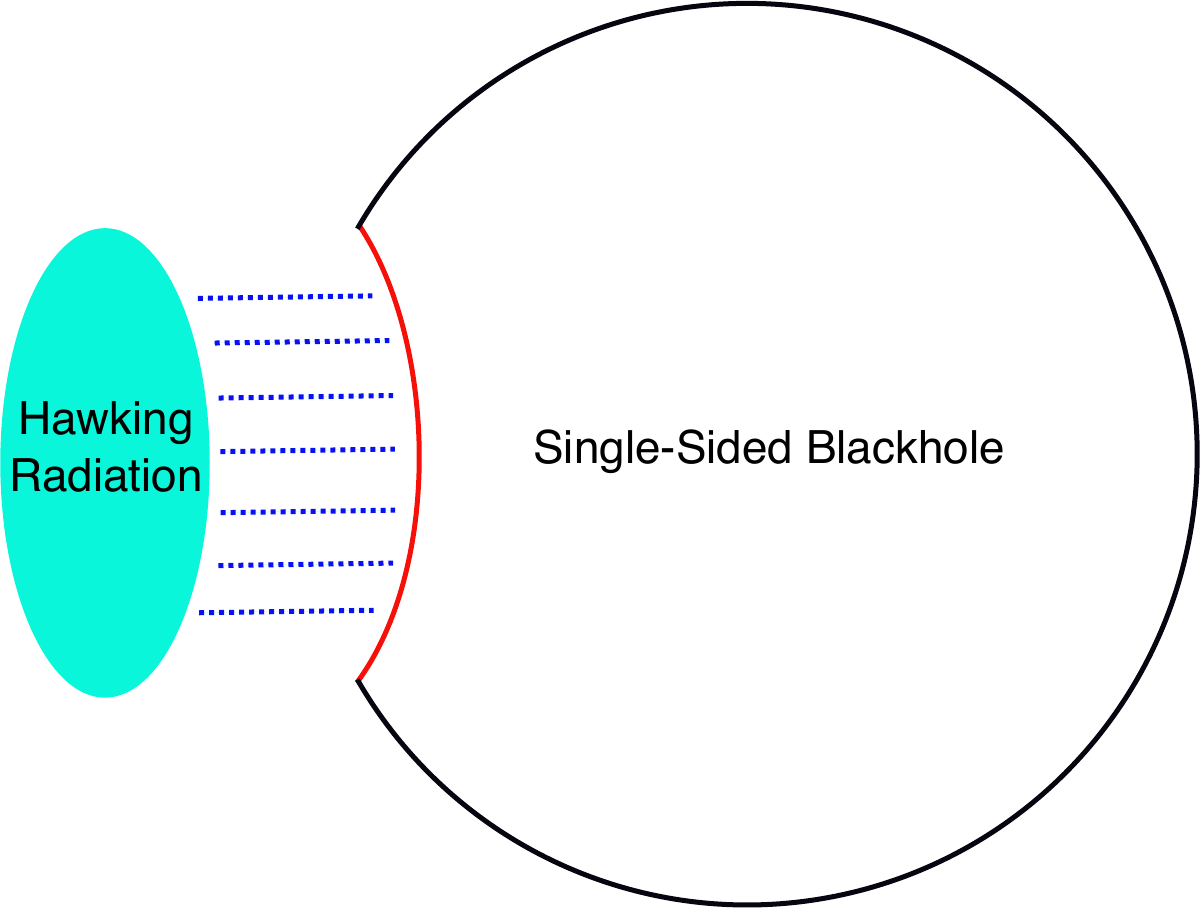}
        \label{1_py_1}
    \end{subfigure}
    \caption{Illustration of a single-sided blackhole entangled with Hawking radiation in its interior}
    \label{fig:singl_sided_illustration}
\end{figure}

Following~\cite{Lin:2022rbf,Cao:2025pir,Rajgadia:2026ask}, we can interpret our chord diagram as a single-sided blackhole coupled to Hawking radiation in its interior, similar to the replica wormholes studied in~\cite{Penington:2019kki}, see Figure~\ref{fig:singl_sided_illustration} for an illustration. Here the geometry is single-sided due to the projection to the specific quasi-free state of the bath fermions, which is represented by the labeled point on the thermal circle. The construction is similar to the single-sided geometry ending on end-of-the-world(EoW) branes~\cite{Cao:2025pir} and the single-sided geometry resulting from projection to a pure state of the DSSYK fermions~\cite{Rajgadia:2026ask}. Notice that in this case there is no EoW chord which ends on the labeled point, which can be interpreted as tuning the brane tension to infinity such that all chord diagrams with chords ending on the EoW brane vanish. Time evolution in the absence of matter is still governed by the discrete analog of the Liouville dynamics. The non-trivial contraction between matter and gravity operators also suggests non-vanishing one-point functions for $M$, which we will confirm in the next section. Later in the paper we will analyze the algebra of boundary observables for these single-sided blackholes, and show that their types are controlled by the structure of the entanglement between the blackhole and the radiation\footnote{Strictly speaking, we have picked a tensor product $\ket{\Omega_B}\otimes\ket{\text{MAX}}$ where $\ket{\text{MAX}}$ is the maximally entangled state for two copies of the SYK model, while $\ket{\Omega_B}$ is the purification defined in Equation~\ref{bath_fermion_state}. We have picked one copy of the SYK model and all $c_I$ fermions in~\ref{bath_fermion_state} as our system on which our operators act, while the remaining half is then interpreted as radiation to which the single-sided blackhole couples.}. 

\section{One and Two Point Functions}
\label{section:4}
With the chord rules at hand, we can now compute correlation functions of the hybrid chord DSSYK model defined in Section~\ref{section:3}. By implementing the methodology in~\cite{Berkooz:2018jqr}, we can in fact calculate any multi-point correlators. But in this paper we will mainly focus on one and two-point functions. 

\subsection{One-Point Functions}

\begin{figure}[t]
    \centering
    \begin{subfigure}[b]{0.3\textwidth}
        \centering
        \includegraphics[width=\textwidth]{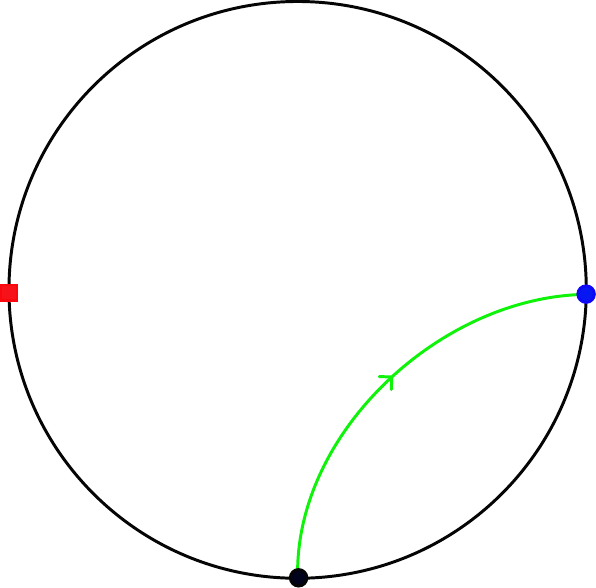}
        \caption{}
        \label{one_pt_1}
    \end{subfigure}
    \hspace{40pt}
    \begin{subfigure}[b]{0.3\textwidth}
        \centering
        \includegraphics[width=\textwidth]{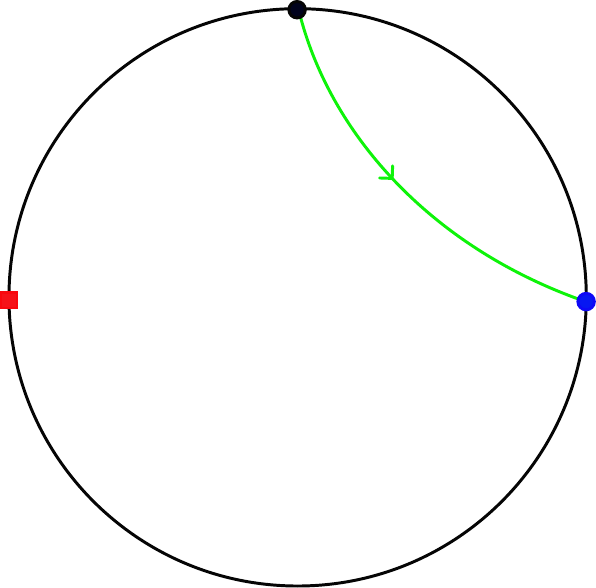}
        \caption{}
        \label{one_pt_2}
    \end{subfigure}
    \caption{Two possible configurations of the hybrid chord contributing to one-point functions.}
    \label{fig:one_pt_function}
\end{figure}

In contrast to the ordinary DSSYK model, in the presence of hybrid chords the one-point functions $\expval{\Tr_\psi e^{\b_1H}Me^{\b_2H}}$\footnote{In the following we will ignore the subscript $\Omega_B$ for the average for simplicity.} do not vanish identically due to the possibility to contract the single $M$ with $H$ insertions. This is somewhat similar to the case in~\cite{Kourkoulou:2017zaj} where correlation functions are calculated for a SYK model in a partially entangled thermal state (PETS) where one-point functions do not vanish, despite that we are projecting the bath fermions instead of SYK fermions. In order to compute one-point functions we need to evaluate chord diagrams as shown in Figure~\ref{fig:one_pt_function}.
In fact these diagrams take the form of two-point functions in the ordinary DSSYK model, since once the $M$ insertion is contracted with one of the $H$ insertions, other $H$ insertions have to contract in the same way as in the absence of hybrid chords. In the following we will denote these two-point functions as $G_{1a}(k_1,k_2,k_3)$ and $G_{1b}(k_1,k_2,k_3)$, where $k_1,k_2,k_3$ are the numbers of $H$ insertions in the three intervals separated by the $HM$ chord, see Figure~\ref{fig:one_pt_function}. The general two-point function is given by~\cite{Berkooz:2018jqr}
\begin{align}
    \expval{\Tr_\psi(H^{k_1} M H^{k_2} M H^{k_3})}&=\int_0^\pi \prod_{j=1,2}
    \frac{d\theta_j}{2\pi}(q,e^{\pm 2i\theta_j};q)_\infty\bigg(\frac{2x_j}{\sqrt{1-q}}\bigg)^{k_j'}\frac{(\tilde q^2,q)_\infty}{(\tilde qe^{(\pm i\theta_1\pm i\theta_2)};q)_\infty}\nonumber\\
    &=\int_0^\pi d\mu(\theta_i)\prod_i \bigg(\frac{2x_j}{\sqrt{1-q}}\bigg)^{k_j'}
\end{align}
where we have defined $x_i=\cos\theta_i$, $k_1'=k_1+k_3$ and $k'_2=k_2$, $\tilde q$ is the crossing factor between $M$ chords and $H$ chords, and in our case $\tilde q=q$. For simplicity we have made the shortcut $d\mu(\theta_i)$ for the integration measure which is independent of $k_i$. Now we expand the exponentials in $\expval{\Tr_\psi e^{\b_1H}Me^{\b_2H}}$, contract $M$ with on of the $H$ insertions, compute the resulting diagrams using the two-point functions above, and sum over all terms with different numbers of $H$ insertions. Summing over all diagrams of the form Figure~\ref{one_pt_1} gives
\begin{equation}
    \frac{i\theta}{E_0}\int_0^\pi d\mu(\theta_i)\bigg[\frac{e^{ E_0(\b_1x_1+\b_2x_2)}-e^{E_0(\b_1x_1+\b_2x_1)}}{x_2-x_1}\bigg]
\end{equation}
while summing over all diagrams of the form Figure~\ref{one_pt_2} gives
\begin{equation}
    -\frac{i\theta}{E_0}\int_0^\pi d\mu(\theta_i)\bigg[\frac{e^{ E_0(\b_2x_1+\b_1x_2)}-e^{E_0(\b_1x_1+\b_2x_1)}}{x_2-x_1}\bigg]
\end{equation}
Here we have used the summation formula
\begin{equation}
    \sum_{m,n=0}^\infty\frac{x^my^n}{(m+n+1)!}=\frac{e^x-e^y}{x-y}
\end{equation}
The one point function is thus given by
\begin{equation}
    \expval{\Tr_\psi e^{\b_1H}Me^{\b_2H}}=\f{i\theta}{E_0}\int_0^\pi d\mu(\theta_i)
    \f{e^{E_0(\b_1x_1+\b_2x_2)}-e^{E_0(\b_2x_1+\b_1x_2)}}{x_2-x_1}
\end{equation}
Generally, we are interested in the correlation functions where we insert matter operators on the thermal circle, this amounts to study correlation functions of the form 
\begin{equation}
    \expval{\Tr_\psi e^{-(\beta-\tau)H}Me^{-\tau H}}
\end{equation}
where $\tau\in[0,\beta]$. Plugging into the expression above we get 
\begin{equation}
    \expval{\Tr_\psi e^{-(\beta-\tau)H}Me^{-\tau H}}=\frac{2i\theta}{E_0}\int_0^\pi d\mu(\theta_i)\;e^{-\frac{\beta E_0}{2}(x_1+x_2)}
    \f{\sinh[E_0(\f{\beta}{2}-\tau)(x_2-x_1)]}{x_2-x_1}
\end{equation}
which vanishes when $M$ is inserted at the symmetric position $\tau=\frac{\beta}{2}$. We can also start from the `thermal' state prepared by a $\tau=\frac{\beta}{2}$ Euclidean time evolution followed by a $it$ evolution in Lorentzian time. This amounts to taking $\tau=\frac{\beta}{2}+it$, which gives 
\begin{equation}
    G_1(\beta,t)=\frac{2\theta}{E_0}\int_0^\pi d\mu(\theta_i)\;e^{-\frac{\beta E_0}{2}(x_1+x_2)}
    \f{\sin[E_0t(x_2-x_1)]}{x_2-x_1}
\end{equation}
Notice that the Lorentzian one-point function $G_1(\beta,t)$ is real. For $t\ra 0$, $(x_2-x_1)$ drops out and the one-point function becomes linear in $t$, which gives
\begin{equation}
    G_1(\beta, t)=2\theta t\int_0^\pi d\mu(\theta_i)\;e^{-\frac{\beta E_0}{2}(x_1+x_2)}
\end{equation}
which is linear in $t$. On the other hand, for large $t$ we can use the following expression for the delta function:
\begin{equation}
    \lim_{\lam\ra \infty}\f{\sin (\lam x)}{x}=\pi \delta(x)
\end{equation}
the one-point function then becomes
\begin{equation}
    G_1(\beta, t)\sim 2\theta \pi\int_0^\pi d\mu(\theta_i)  e^{-\frac{\beta E_0}{2}(x_1+x_2)}\delta[E_0(x_2-x_1)]
\end{equation}
Integrating out the delta function gives
\begin{equation}
    \lim_{t\ra \infty}G_1(\beta,t)=\frac{2\theta\pi}{E_0}\int_0^\pi d\theta' \;\frac{\rho(\theta')^2}{\sin\theta'}\frac{(q^2,q)_\infty}{( qe^{(\pm i\theta'\pm i\theta')};q)_\infty}e^{-\beta E_0\cos \theta'}
\end{equation}
where $\rho(\theta')$ is the spectral density defined in Section~\ref{section:2}. Notice that the divergence caused by the $\frac{1}{\sin\theta'}$ factor at $\theta'=0,\pi$ is only prima facie, as $\rho(\theta')$ contains a factor $(1-e^{2i\theta'})(1-e^{-2i\theta'})=4\sin^2\theta'$, which cancels the divergent factor $\frac{1}{\sin\theta'}$. Thus the one-point function always saturates at a finite value depending on $\beta$.

\subsection{Two-Point Functions}
\begin{figure}[t]
    \centering
    \begin{subfigure}[b]{0.3\textwidth}
        \centering
        \includegraphics[width=\textwidth]{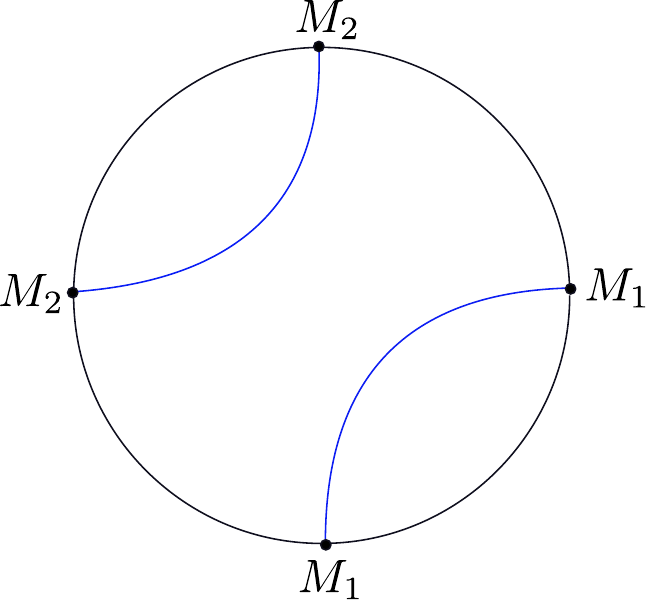}
        \caption{}
        \label{one_pt_1}
    \end{subfigure}
    \hspace{40pt}
    \begin{subfigure}[b]{0.3\textwidth}
        \centering
        \includegraphics[width=\textwidth]{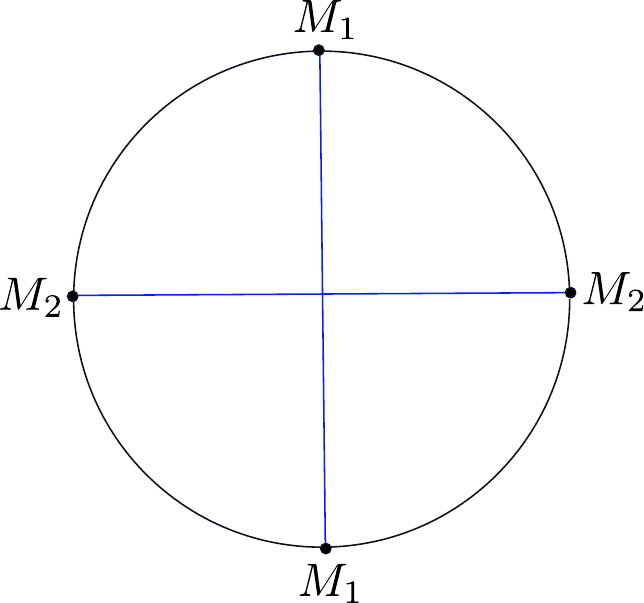}
        \caption{}
        \label{one_pt_2}
    \end{subfigure}
    \caption{Uncrossing and crossing chord diagrams occuring in four-point functions.}
    \label{fig:uncrossing_and_crossing}
\end{figure}

Now we proceed to the computation of two-point functions. Similar to the one-point functions case, two-point functions in the presence of hybrid chords can be generally written as four-point functions in the ordinary DSSYK model, which have been worked out analytically in~\cite{Berkooz:2018jqr}. There are two different types of contributions to four point functions dubbed as crossing and non-crossing terms, as shown in Figure~\ref{fig:uncrossing_and_crossing}.

\begin{figure}[p]
    \centering
    \begin{subfigure}[b]{0.25\textwidth}
        \centering
        \includegraphics[width=\textwidth]{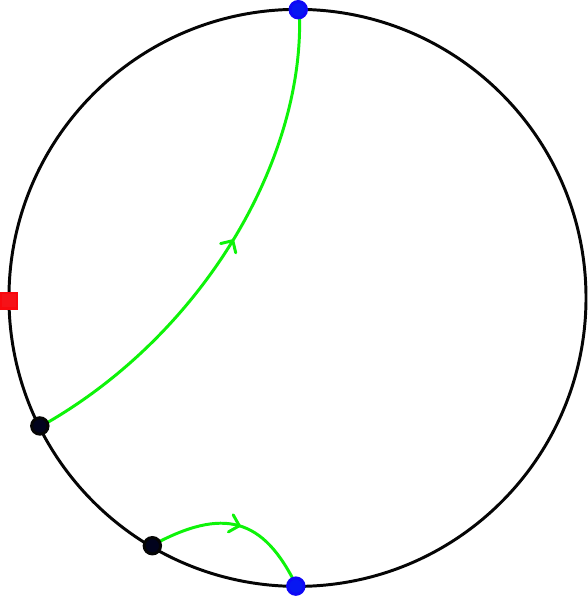}
        \caption{}
        \label{two_pt_1}
    \end{subfigure}
    \hfill
    \begin{subfigure}[b]{0.25\textwidth}
        \centering
        \includegraphics[width=\textwidth]{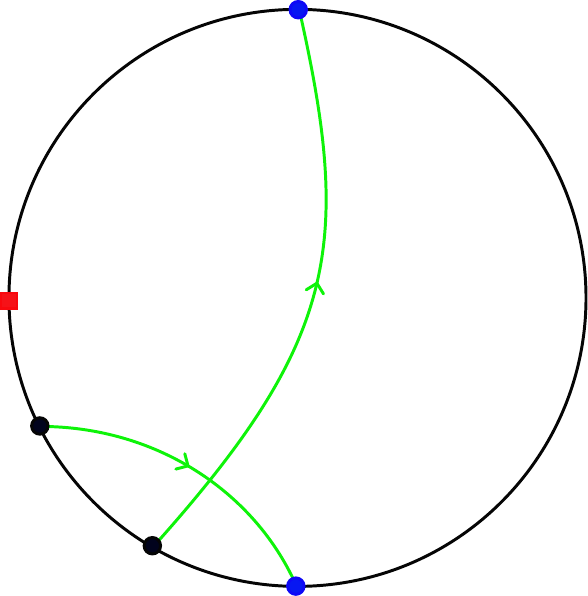}
        \caption{}
        \label{two_pt_2}
    \end{subfigure}
    \hfill
    \begin{subfigure}[b]{0.25\textwidth}
        \centering
        \includegraphics[width=\textwidth]{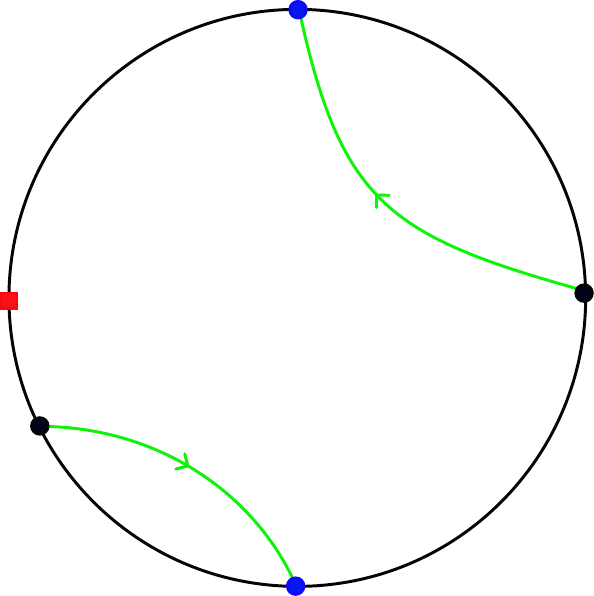}
        \caption{}
        \label{two_pt_3}
    \end{subfigure}

    \vspace{20pt}
    \begin{subfigure}[b]{0.25\textwidth}
        \centering
        \includegraphics[width=\textwidth]{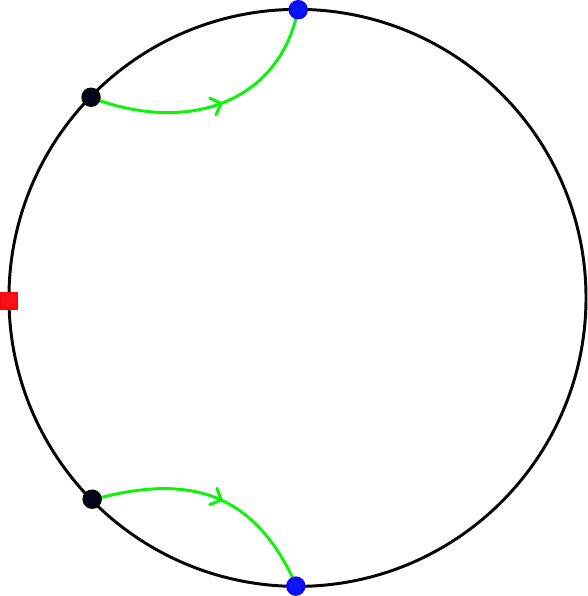}
        \caption{}
        \label{two_pt_4}
    \end{subfigure}
    \hfill
    \begin{subfigure}[b]{0.25\textwidth}
        \centering
        \includegraphics[width=\textwidth]{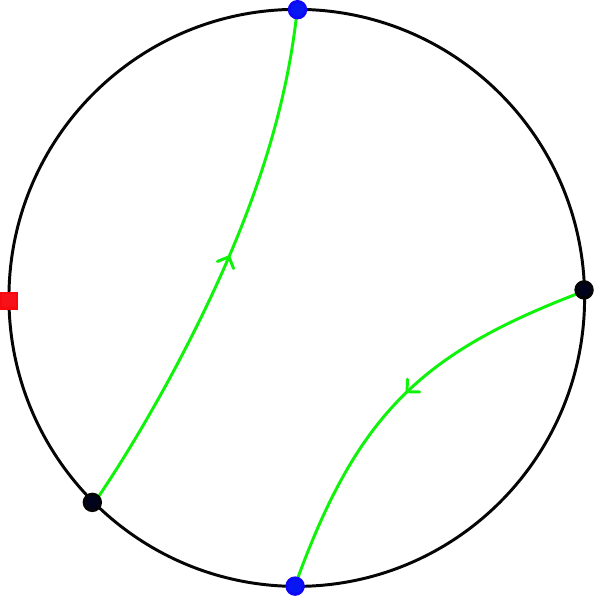}
        \caption{}
        \label{two_pt_5}
    \end{subfigure}
    \hfill
    \begin{subfigure}[b]{0.25\textwidth}
        \centering
        \includegraphics[width=\textwidth]{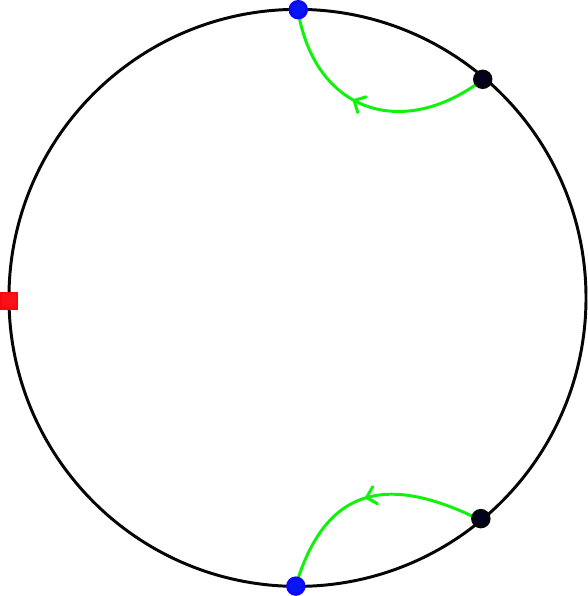}
        \caption{}
        \label{two_pt_6}
    \end{subfigure}

    \vspace{20pt}
    \begin{subfigure}[b]{0.25\textwidth}
        \centering
        \includegraphics[width=\textwidth]{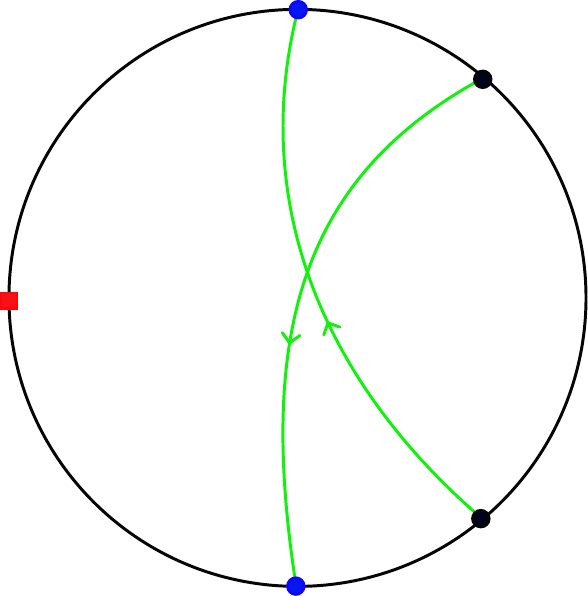}
        \caption{}
        \label{two_pt_7}
    \end{subfigure}
    \hfill
    \begin{subfigure}[b]{0.25\textwidth}
        \centering
        \includegraphics[width=\textwidth]{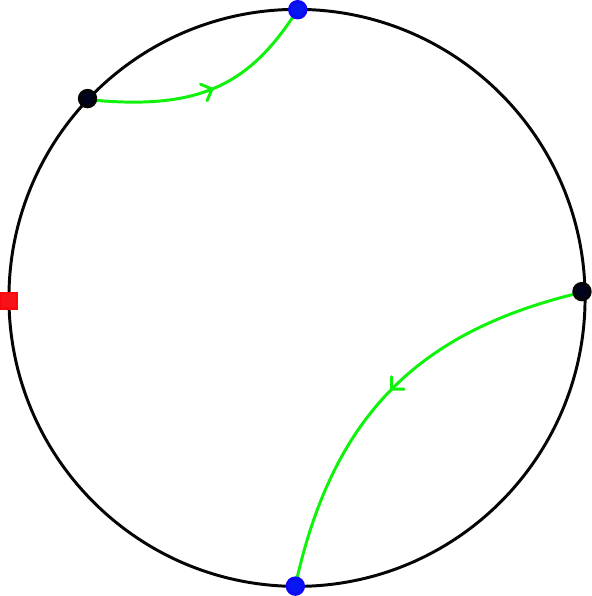}
        \caption{}
        \label{two_pt_8}
    \end{subfigure}
    \hfill
    \begin{subfigure}[b]{0.25\textwidth}
        \centering
        \includegraphics[width=\textwidth]{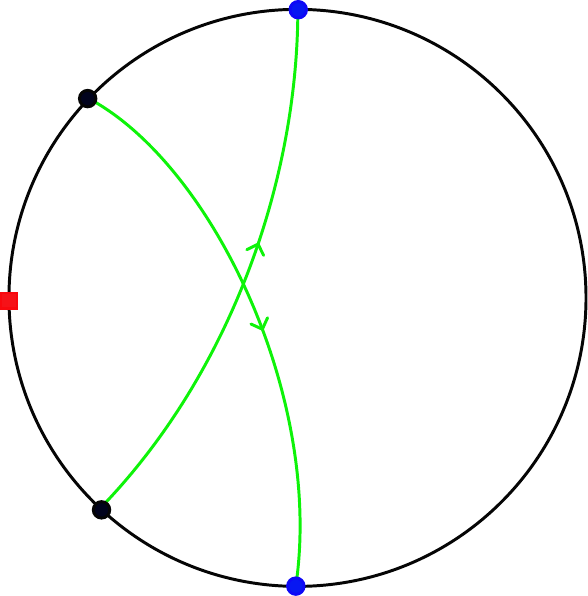}
        \caption{}
        \label{two_pt_9}
    \end{subfigure}

    \vspace{20pt}
    \begin{subfigure}[b]{0.25\textwidth}
        \centering
        \includegraphics[width=\textwidth]{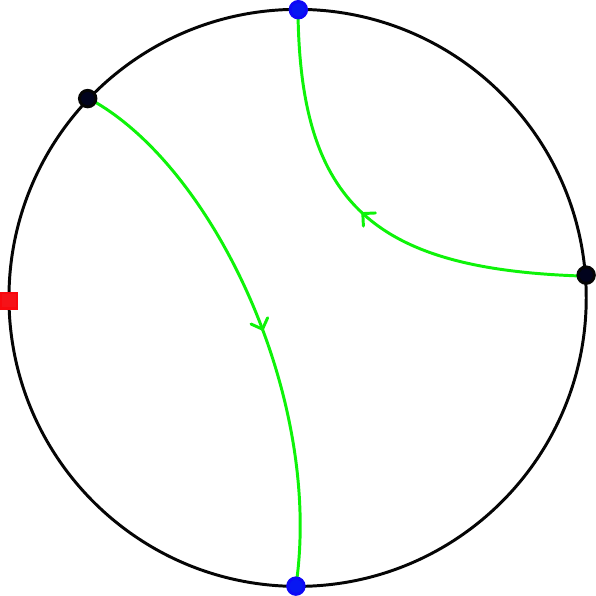}
        \caption{}
        \label{two_pt_10}
    \end{subfigure}
    \hfill
    \begin{subfigure}[b]{0.25\textwidth}
        \centering
        \includegraphics[width=\textwidth]{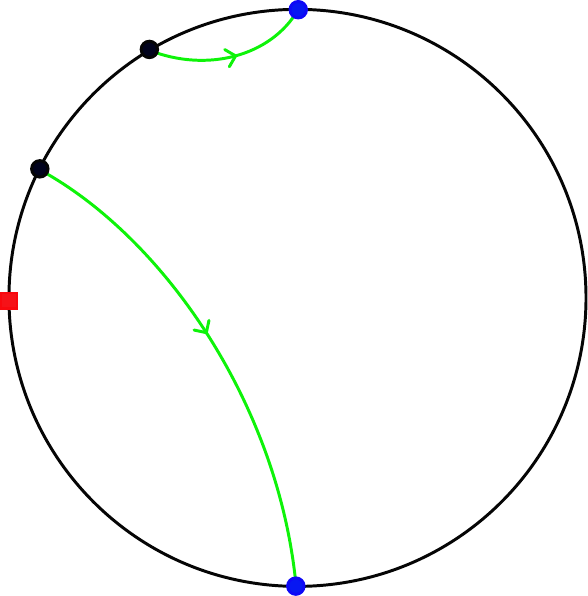}
        \caption{}
        \label{two_pt_11}
    \end{subfigure}
    \hfill
    \begin{subfigure}[b]{0.25\textwidth}
        \centering
        \includegraphics[width=\textwidth]{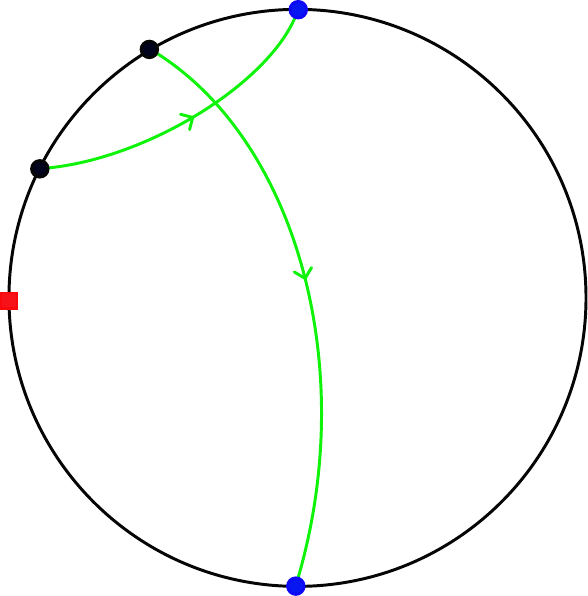}
        \caption{}
        \label{two_pt_12}
    \end{subfigure}
    \caption{Twelve possible configurations of the hybrid chords appearing in the two-point functions.}
    \label{fig:two_pt_function}
\end{figure}
For non-crossing terms we have 
\begin{align}\label{non_crossing}
    &\tr(\wick{H^{k_1} \c2 M_1 H^{k_2} \c1 M_2 H^{k_3} \c1 M_2 H^{k_4}\c2 M_1})
    \nonumber\\
    &=\int_0^\pi\prod_{j=1}^{3}\bigg[(q,e^{\pm 2i\theta_j};q)_\infty\big(\frac{2x_j}{\sqrt{1-q}}\big)^{k'_j}\bigg]
    \prod_{k=1}^{2}\frac{(q_k;q)_\infty}{(q_ke^{i(\pm i\theta_k\pm i\theta_{k+1})};q)_\infty}\nonumber\\
    &=\int_0^\pi d\mu_{n}(\theta_i)\prod_{i=1}^3\bigg(\frac{2x_j}{\sqrt{1-q}}\bigg)^{k'_j}
\end{align}
where again we write $d\mu_{n}(\theta_i)$ for the integration measure which is $k_i$ independent. And we define $k_1'=k_1,k_2'=k_2+k_4,k_3'=k_3$. $q_1,q_2$ are the crossing factors between two types of matter chords and the gravity chords. In our case they all equal to $q$. The crossing term is much more complicated, which is 
\begin{align}\label{crossing}
    &\wick{\tr(H^{k_1} \c1 M_1 H^{k_2} \c2 M_2 H^{k_3} \c1 M_1 H^{k_4}\c2 M_2)}\nonumber\\
    &=q_{12}\int_0^\pi\prod_{j=1}^{4}\bigg[(q,e^{\pm 2i\theta_j};q)_\infty\big(\frac{2x_j}{\sqrt{1-q}}\big)^{k_j}\bigg]
    F(\theta_1,\theta_2,\theta_3,\theta_4)\nonumber\\
    &=\int_0^\pi d\mu_{c}(\theta_i)\prod_{i=1}^4\bigg(\frac{2x_j}{\sqrt{1-q}}\bigg)^{k_j}
\end{align}
here $q_{12}$ is the crossing factor between $M_1$ and $M_2$ chords. The function $F(\t_1,\t_2,\t_3,\t_4)$ is given by the following cumbersome expression
\begin{align}
    F(\t_1,\t_2,\t_3,\t_4)&=\frac{(q_1e^{-i(\theta_2+\theta_3)},q_1q_2e^{i(\theta_3\pm \theta_1)},q_1q_2e^{i(\theta_2\pm\theta_4};q)_\infty}{(q_1q_2^2e^{i(\theta_2+\theta_3)};q)_\infty}\nonumber\\
    &\times\frac{(q_1,q_2^2,q_2^2;q)_\infty}{(q_1e^{i(\pm \theta_2\pm\theta_3)},q_1e^{i(\pm\theta_1\pm\theta_4)},q_2e^{i(\pm\theta_1\pm\theta_2)},q_2e^{i(\pm\theta_3\pm\theta_4)};q)_\infty}\nonumber\\
    &\times_8W_7(\frac{q_1q_2^2e^{i(\theta_2+\theta_3)}}{q};q_1e^{i(\theta_2+\theta_3)},q_2e^{i(\theta_2\pm\theta_1)},q_2e^{i(\theta_3\pm\theta_4)};q,q_1e^{-i(\theta_2+\theta_3)})
\end{align}
With these results we can now evaluate the two-point functions. We are generally interested in correlation functions of the form
\begin{equation}
    \expval{\Tr_\psi e^{-(\beta-\tau_2)H}Me^{-(\tau_2-\tau_1)H}Me^{-\tau_1 H}}
\end{equation}
where $0<\tau_1<\tau_2<\beta$. This amounts to insert two $M$ operators at $\tau_{1,2}$ on the thermal circle. Now there are two matter operator insertions. One possibility is to contract the two matter insertions, which gives the two-point function of the ordinary DSSYK model. The extra contribution again comes from contracting $M$ with $H$ insertions. Similar to the supersymmetric DSSYK model studied in~\cite{Berkooz:2020xne}, there are twelve topologically distinct ways for the contraction, as shown in Figure~\ref{fig:two_pt_function}. Eight of them take the form of non-crossing four-point functions while the other four take the form of crossing four-point functions. Summing up all contributing diagrams gives 
\begin{equation}\label{two_point_ds}
    G_2(\beta_1,\beta_2,\beta_3)=G_2^{(0)}(\beta_2,\beta_1+\beta_3)+
    \frac{\theta^2}{E_0^2}\int_0^\pi d\mu_n(\theta_i) K_n(\beta_i)
    +\frac{q\theta^2}{E_0^2}\int_0^\pi d\mu_c(\theta_i) K_c(\beta_i)
\end{equation}
where $G_2^0(\beta_1,\beta_2)=\Tr(Me^{\beta_1 H}Me^{\beta_2 H})$ is the two point correlation function for the ordinary DSSYK model. $K_n$ and $K_c$ are kernels depending on $\beta_i$. Details of the diagrammatic computation and the definitions for $K_n$ and $K_c$ are included in Appendix~\ref{app:a}. The Lorentzian correlators in the thermal state can again be obtained by taking $\tau_{1,2}=\frac{\beta}{2}+it_{1,2}$. Notice that here due to the presence of two matter operators at the same $\text{Re}(\tau)$, we have to pay attention to their ordering. This can be easily done by adding small imaginary parts $\pm \epsilon$ to $\tau_{1,2}$.

\subsection{Correlation Functions from Collective Fields}
All of our analysis up to this point has been performed in the double-scaling limit, while it is natural to extend our discussion to the case $q\sim O(1)$ where most studies of the SYK model take place, and compare with the double-scaling limit results. From the discussion above it is easy to see that introducing non-commutating coupling constants does not result in a difference in the partition function, and the effect of non-commutating coupling kicks in only at the level of correlation functions. In this subsection we compute the one and two-body correlation functions using the traditional $G\Sigma$ collective field approach and we will see that the correlation functions qualitatively agree with their partners in the double-scaling limit. We will change our scaling of the coupling constant from Equation~\ref{scaling} to $J^2=\frac{(p-1)!\mathcal J^2}{N^{p-1}}$ such that the energy of the system manifestly scales with $N$, which makes the large $N$ limit easier to handle. And for simplicity in the following we will set the couplings for both $H$ and $M$ to be equal.  

To compute arbitrary correlation functions, we need the following path integral
\begin{equation}
    Z(\beta,\e)=\avg{\int d\psi \; e^{-S_{SYK}-\int_0^\beta d\tau\e(\tau) M(\tau)}}
\end{equation}
where $S_{SYK}=\int_0^\beta d\tau (\frac{1}{4}\psi_i\partial_\tau \psi_i+H)$ is the Euclidean action, the $\frac{1}{4}$ coefficient in the kinetic term results from our choice of normalization $\psi^2_i=1$, which is consistent with the double-scaling case, $\e(\tau)$ is an arbitrary function, and matter correlation functions are given by taking functional derivatives with respect to $\e(\tau)$ as usual. The overall averaging is taken with respect to the quasi-free states for $\chi_I$ and $\tilde\chi_I$. This average is equivalent to a fermionic path integral in $\chi_I$ and $\tilde\chi_I$ with trivial Hamiltonian, with their correlation functions given by
\begin{equation}
    \avg{T\chi^a_I(\tau)\chi^b_{I'}(\tau')}=\sgn(\tau-\tau')\delta_{ab}\delta_{II'}+\theta\sigma^y_{ab}
\end{equation}
where the indices $a,b$ takes values in $0,1$, denoting $\chi$ or $\tilde \chi$, and $\sigma^y$ is the Pauli matrix. Now we can perform the usual $G\Sigma$ analysis by introducing the collective fields 
\begin{equation}
    G(\tau,\tau')=\frac{1}{N}\sum_i\psi_i(\tau)\psi_i(\tau')
\end{equation}
We insert the following identity into the path integral 
\begin{equation}
    1=\int DGD\S \;\exp\bigg\{-\frac{N}{2}\int d\tau d\tau' \S(\tau,\tau')\big[G(\tau,\tau')-\frac{1}{N}\sum_i\psi_i(\tau)\psi_i(\tau')
    \big]
    \bigg\}
\end{equation}
where $\S(\tau,\tau')$ is again taken to be anti-symmetric under exchanging arguments, and the integration path of $\S$ is along the imaginary axis, the overall factor $\frac{1}{2}$ accounts for the fact that the function being integrated is symmetric so each pair of points will be counted twice. Without matter fields, taking expectation values with the quasi-free state, equating $G=\frac{1}{N}\sum_i \psi_i(\tau)\psi_i(\tau')$ and integrating out $\psi_i$ gives 
\begin{equation}
    Z(\beta,0)=\int D\S DG\;e^{NS_0}
\end{equation}
where 
\begin{equation}
    S_0=\ln\text{Pf}(\f{1}{2}\partial_\tau-\S)+\f{\mJ^2}{2p}\int d\tau d\tau' \sgn(\tau-\tau')G^p(\tau,\tau')-\frac{1}{2}\int d\tau d\tau'\S(\tau,\tau') G(\tau,\tau')
\end{equation}
The Dyson-Schwinger equation now becomes 
\begin{align}
    G(\tau,\tau')&=(\frac{1}{2}\partial_\tau-\S)^{-1}\nonumber\\
    \S(\tau,\tau')&=\mJ^2\sgn(\tau-\tau')G^{p-1}(\tau,\tau')
\end{align}
Since we have taken $p$ to be odd now, the extra sign function is exactly required to keep $\S$ anti-symmetric. It is easy to check that in this case we still have the conformal solution in the $\mJ\ra \infty$ limit and the Schwarzian dynamics for fluctuations near the conformal limit, the only difference is that the value of $p$ is now odd.

The subtlety enters when we compute the path integral in the presence of a matter source, in this case since $\chi_I$ and $\tilde \chi_I$ have non-trivial interactions, we end up with the following generating functional for correlation functions
\begin{equation}
    Z(\beta,\e)=\int DG D\S\;e^{N(S_0+S_\e)}
\end{equation}
where 
\begin{equation}
    S_\e=\frac{\mJ^2}{2p}\int d\tau d\tau' \big[\sgn(\tau-\tau')\e(\tau) \e(\tau')-2i\theta \e(\tau)\big]G^p(\tau,\tau')
\end{equation}
Notice that in the second term the function being integrated no longer has symmetries upon exchanging arguments. By taking functional derivatives in $\e(\tau)$ we can get arbitrary correlation functions. In particular, there is a one-point function which does not vanish in general given by
\begin{equation}\label{one_point_finite}
    \avg{M(\tau)}=-\frac{i\theta N\mJ^2}{p} \avg{\int_0^\beta d\tau' G^p(\tau,\tau')}
\end{equation}
and the two-point correlation function becomes
\begin{align}\label{two_point_finite}
    \avg{M(\tau_1)M(\tau_2)}_c\nonumber&=\frac{N\mJ^2}{p}\avg{\sgn(\tau-\tau')G^p(\tau,\tau')}\nonumber\\
    &-\bigg(\frac{\theta N\mJ^2}{p}\bigg)^2\avg{\int d\tau_1' G^p(\tau_1,\tau_1')\int d\tau_2' G^p(\tau_2,\tau_2')}_c
\end{align}
where the expectation values are taken with respect to the $G\S$ action, and the subscript $c$ denotes the connected part. Notice that these correlation functions contain the term $\int d\tau' G^p(\tau,\tau')$, which means that they receive non-trivial contributions from contracting with the background geometry, which is exactly the reminiscent of the contributions from hybrid chords in the double-scaling limit. 

In the large-$N$ limit, the correlation functions above can be computed explicitly by solving Schwinger-Dyson equations. Specifically, in the conformal limit $\beta \mJ\gg 1$ the saddle point correlation function is given by
\begin{equation}
    G(\tau)=\frac{b}{\mJ^2}\sgn(\tau)\bigg[\frac{\pi}{\beta \sin(\frac{\pi \tau}{\beta})}\bigg]^{\frac{2}{p}}
\end{equation}
where $b$ is fixed by $b^p\mJ^2=\frac{(\f{1}{2}-\f{1}{p})\tan\f{\pi}{p}}{\pi}$. To the leading order in $N$ we can substitute the saddle point $G$ into Equation~\ref{one_point_finite} to evaluate the one-point function. Completing the integral by noticing that $G(\tau,\tau')$ is translation invariant and flips sign under exchanging arguments gives 
\begin{equation}
    \avg{M(\tau)}=\frac{2\pi i\theta NB}{p\,\beta}\cot\frac{\pi\tau}{\beta}
\end{equation}
where $B=\mJ^2b^p$. Notice that if we insert $M(\tau)$ at half thermal circle and analytically continue $\tau\ra \frac{\beta}{2}+it$, we have
\begin{equation}
    \avg{M(\frac{\b}{2}+it)}=\frac{2\pi\theta NB}{p\,\beta}\tanh\frac{\pi t}{\beta}
\end{equation}
The result is linear in $\theta$, increases linearly for small $t$ and saturates for $t\ra \infty$, which agrees with the double-scaling limit results above. 

Now we look at the two-point functions in the conformal limit and we will again see the contributions from four-point functions as in the double-scaling limit above. In Equation~\ref{two_point_finite} the first term is simply obtained by inserting the saddle point solution of $G$ into the equation, so we only need to compute the second term. Since we are interested in the connected part only we are computing the fluctuation 
\begin{equation}
    p^2\avg{\int d\tau_1' G^{p-1}(\tau_1,\tau'_1)\delta G(\tau_1,\tau_1')\int d\tau_2' G^{p-1}(\tau_2,\tau'_2)\delta G(\tau_2,\tau_2')}
\end{equation}
where $\delta G$ means the fluctuation around the saddle. We know that the fluctuation is in fact captured by the fermion four-point function~\cite{Maldacena:2016hyu}
\begin{equation}
    \langle\delta G(\tau_1,\tau_2)\,\delta G(\tau_3,\tau_4)\rangle=\frac1N\mathcal F(\tau_1,\tau_2;\tau_3,\tau_4)+O(N^{-2})
\end{equation}
where to leading order in $\frac{1}{N}$ the function $\mF$ is defined as 
\begin{equation}
    \mathcal F(\tau_1,\tau_2;\tau_3,\tau_4)=\frac1N\sum_{i,j}\avg{T\psi_i(\tau_1)\psi_i(\tau_2)\psi_j(\tau_3)\psi_j(\tau_4)}_{c}
\end{equation}
Putting pieces together we obtain, to the leading order in $N$
\begin{align}
    \avg{M(\tau_1)M(\tau_2)}_c&=\frac{N\mathcal{J}^2}{p}\,|G(\tau_{12})|^p-\theta^2 N\mathcal{J}^4\int_0^\beta d\tau_3\,d\tau_4\;
    |G(\tau_{13})|^{p-1}\,|G(\tau_{24})|^{p-1}\,
    \mathcal{F}(\tau_1,\tau_3;\tau_2,\tau_4)
\end{align}
Again the two-point function contains a piece involving four-point functions of the ordinary SYK model. This is the reminiscent of the last two terms in Equation~\ref{two_point_ds}, with both of them scaling as $\theta^2$. 

Before ending the section we briefly discuss how the matter couple to the Schwarzian in this case. This goes exactly in the same way as in the ordinary SYK, we reparametrize the saddle point $G$ as 
\begin{equation}
    G(\tau_1,\tau_2)\ra [f'(\tau_1)f'(\tau_2)]^{\f{1}{p}} G(f(\tau_1),f(\tau_2))
\end{equation}
in the strict conformal limit this will not cause a change in the action, but upon adding back the $\partial_\tau$ we generate the Schwarzian action. 
\begin{equation}
    S_{\text{Sch}}=-C\int d\tau\;\{\tan\frac{\varphi}{2},\tau\}
\end{equation}
with $\varphi:[0,2\pi)\ra[0,2\pi)$ the reparametrization mode on the thermal circle where we have rescaled the thermal time to be $\frac{2\pi \tau}{\beta}$. At finite temperature the generating functional is 
\begin{equation}
Z[\varepsilon]\simeq\int\mathcal{D}\varphi\;e^{-S_{\rm Sch}[\varphi]+S_M}
\end{equation}
$S_M$ is the interaction term between matter and gravity 
\begin{equation}
    S_M=\exp\left[-\frac{i\theta NB}{p}\int_0^\beta d\tau\,\varepsilon(\tau)\,X_\varphi(\tau)
    +\frac{NB}{2p}\int_0^\beta d\tau_1\,d\tau_2\,
\varepsilon(\tau_1)\varepsilon(\tau_2)\,\Phi_\varphi(\tau_1,\tau_2)\right]
\end{equation}
where 
\begin{equation}
\Phi_\varphi(\tau_1,\tau_2)=\frac{\varphi'(\tau_1)\varphi'(\tau_2)}{4\sin^2\frac{\varphi(\tau_1)-\varphi(\tau_2)}{2}},\qquad
X_\varphi(\tau)=\partial_\tau\log\frac{f'(\tau)f'(0)}{\bigl(f(\tau)-f(0)\bigr)^2},\qquad
f=\tan\frac{\varphi}{2},
\end{equation}
The term with $X_\varphi$ is obtained by substituting the reparameterized $G$ into $\int d\tau' G(\tau,\tau')$ and regularize the integration in the vicinity of $\tau=\tau'$ by taking the principle value, which gives a finite result. From this result we see that the matter field couples to the Schwarzian not only through the bilinear term as in the ordinary SYK model, but also through a linear coupling term. Therefore, $M$ no longer acts as if they are primary fields of fixed weights.

\section{Type III Algebras from Chord Diagrams}
\label{section:5}
In this section we discuss the algebra of boundary observables generated by $H$ and $M$, namely 
\begin{equation}
    \mA_R=\{H,M\}''
\end{equation}
As we will see, our algebra furnishes an example of the q-deformed Araki-Woods factors, which has been studied extensively in mathematical literature~\cite{hiai2003q,nou2006asymptotic,bikram2017generator,bikram2022commutants,bikram2023factoriality,bikram2023mixed,kumar2023full,kumar2023conjugate,kumar2024fullness,houdayer2020connes,ding2026structural}. Depending on the state $\ket{\Omega_B}$ of the bath fermions we project to as defined in Equation~\ref{bath_fermion_state}, $\mA_R$ can be a type II$_1$ or a type III$_\lam$ von Neumann algebra. Furthermore, in the presence of more flavors of matter chords, $\mA_R$ can be shown to be of type III$_1$ in general. Since we have interpreted our chord diagrams as a discrete one-sided blackhole coupled to a bath in its interior, the type III-ness of the boundary algebra then indicates the presence of some `horizon' despite the discrete nature of the geometry. This type III-ness, as we discussed in Section~\ref{section:3}, can be understood as a reminiscent of the type-III Araki-Woods factor constructed from the state $\ket{\Omega_B}$. In Appendix~\ref{app:b} we include a short introduction to Araki-Woods factors.  

\subsection{$\mA_R$ as q-Deformed Araki-Woods Algebra}
The definition of q-deformed Araki-Woods algebras is a special case of the q-deformed Gaussians we discussed in Section~\ref{section:2}. The staring point is the \emph{real} Hilbert space $\mH_{flavor}$. Let $U_t$ be a strongly continuous orthogonal group acting on $\mH_{flavor}$, which can be extended to a unitary group acting on the complexification $\mH_{flavor,\mathbb C}$ by linearity. Let $U_t=A^{it}=e^{-iGt}$ be the parametrization of the group $U_t$, where $G$ is the Hermitian generator of the unitary group. $A=e^{-G}$ is then positive definite, which allows us to define the following inner product on $\mH_{flavor,\mathbb C}$:
\begin{equation}
    \avg{x,y}_U=\avg{\f{2A}{1+A}x,y}
\end{equation}
where $\avg{\cdot,\cdot}$ on the right hand side is the ordinary inner product on $\mH_{flavor,\mathbb C}$. Now we can go through the machinery introduced in Section~\ref{section:2} to construct the q-Fock Hilbert space $\mH$ from $\mH_{flavor}$ equipped with the modified inner product $\avg{\cdot,\cdot}_U$, together with the the following algebra acting on $\mH$
\begin{equation}
    \mA_R=\{a^\dagger(s)+a(s)\}''\;\;\;\; s\in \mH_{flavor}
\end{equation}
which is called a q-Araki Woods algebra. It should be noticed here that $s$ only takes values in the \emph{real} Hilbert space $\mH_{flavor}$, which is important for the construction\footnote{If it takes values in the whole complex Hilbert space then the algebra is identical for all choices of the inner product, as we can always choose an orthonormal basis for any Hilbert space}. For q-Araki Woods algebras we have the following theorem~\cite{hiai2003q,kumar2023full}:
\begin{theorem}\label{q-Araki Woods type}
    Let $\mH_\mathbb R$ be a real Hilbert space of at least dimension 2, and $U_t$ be the orthogonal group on $\mH_\mathbb R$. Then the q-Araki Woods von Neumann algebra $\mA_R$ defined above is a non-injective factor of 
    the following types, depending on the spectrum of $A$:\\
    \begin{equation}
    \begin{cases}
    \text{Type II$_1$}\quad G=\{1\}\\
    \text{Type III$_\lam$}\quad G=\{\lambda^n|n\in\mathbb Z\}\\
    \text{Type III$_1$}\quad G=\mathbb R_+
    \end{cases}
    \end{equation}
    where $G$ is the closure of the set generated multiplicatively by the spectrum of $A$. 
\end{theorem}
Now we will show that the inner product rule from the hybrid chord DSSYK model belongs to the second case as long as $\lam_0\neq\lam_1$ in Equation~\ref{bath_fermion_state}, that is, we have a type III$_\lam$ algebra where $\lam$ depends on the state $\ket{\Omega_B}$ of the bath fermions. While in the case where $\lam_0=\lam_1$ we restore the ordinary DSSYK model, which has a type II$_1$ algebra. Take the two-dimensional real Hilbert space, with basis vectors $e_1,e_2$, which satisfies $\avg{e_i,e_j}=\delta_{ij}$. Now we take 
\begin{equation}
    A=e^{\alpha\sigma_2}=\begin{pmatrix}
        \cosh\alpha & -i\sinh \alpha\\
        i\sinh \alpha & \cosh\alpha
    \end{pmatrix}
\end{equation}
The corresponding orthogonal transformation is 
\begin{equation}
    A^{it}=\begin{pmatrix}
        \cos\alpha t & \sin\alpha t \\
        -\sin \alpha t & \cos \alpha t
    \end{pmatrix}
\end{equation}
The inner product is then specified by the matrix
\begin{equation}
    \f{2A}{1+A}=\begin{pmatrix}
        1 & -i\tanh\frac{\alpha}{2} \\
        i\tanh\frac{\alpha}{2} & 1
    \end{pmatrix}
\end{equation}
The inner product is now given by
\begin{align}
    &\avg{e_1,e_2}_U=-\avg{e_2,e_1}_U=i\tanh\f{\alpha}{2}\nonumber\\
    &\avg{e_1,e_1}_U=-\avg{e_2,e_2}_U=1
\end{align}
This is exactly the hybrid chord inner product defined in Equation~\ref{2_chord_hybrid_inner_product} after identifying $\theta=\tanh\frac{\alpha}{2}$. Now we only need to check the spectrum of $A$. After a simple algebra we find that
\begin{equation}\label{spectrum_A}
    \text{Spec}(A)=\{e^{n\alpha}|n\in \mathbb Z\}
\end{equation}
Therefore, according to Theorem~\ref{q-Araki Woods type}, $\mA_R$ is of type III$_\lam$ with $\lam=e^\alpha$ and $\tanh\f{\alpha}{2}=\theta$. The only exception is $\theta=0$, in this case $\text{Spec}(A)=\{1\}$, and $\mA_R$ is of type II$_1$ instead of type III, which is exactly the ordinary DSSYK model with no hybrid chords.

The type III$_\lam$ nature of the algebra $\mA_R$ should be understood as a result of fine-tuning, which depends on the fact that we only included two types of chords. The simplest way to add more flavors of matter is to enlarge the fermion bath to include another set of Majorana fermions, which we denote as $\eta_I$ and $\tilde\eta_I$, analogous to $\chi_I$ and $\chi_I'$ introduced before. Similar to Equation~\ref{mixed_fermion_correlator}, we choose the mixed state for $\eta_I$ and $\tilde \eta_I$ such that their correlation function satisfies  
\begin{equation}
    \expval{\eta_I\tilde\eta_I}= -i\theta'
\end{equation}
For simplicity we assume that $\eta_I$ and $\tilde\eta_I$ have trivial correlation with $\chi_I$ and $\tilde\chi_I$. Accordingly, we define two new matter operators
\begin{align}
    M_1&=i^{\f{p+1}{2}} J_1\sum_{i_1<i_2\ldots <i_p} \eta_{i_1i_2\ldots i_p}\psi_{i_1}\psi_{i_2}\ldots \psi_{i_p}\nonumber\\
    M_2&=i^{\f{p+1}{2}} J_2\sum_{i_1<i_2\ldots <i_p} \tilde\eta_{i_1i_2\ldots i_p}\psi_{i_1}\psi_{i_2}\ldots \psi_{i_p}
\end{align}
Now the model contains two different kinds of hybrid chords, namely $HM$ chords and $M_1M_2$ chords. The boundary algebra is 
\begin{equation}
    \mA_R=\{H,M,M_1,M_2\}''
\end{equation}
The $A$ matrix which defines the inner product becomes
\begin{equation}
    A=\begin{pmatrix}
        \cosh\alpha & -i\sinh \alpha\\
        i\sinh \alpha & \cosh\alpha
    \end{pmatrix}\oplus
    \begin{pmatrix}
        \cosh\alpha' & -i\sinh \alpha'\\
        i\sinh \alpha' & \cosh\alpha'
        \end{pmatrix}
\end{equation}
with $\alpha$ the same as before, and $\alpha'$ fixed by $\tanh\f{\alpha'}{2}=\theta'$. The spectrum becomes
\begin{equation}
    \text{Spec}(A)=\{\lam^m(\lam')^n|m,n\in\mathbb Z\}
\end{equation}
where $\lam'=e^{\alpha'}$. When $\ln \lambda$ and $\ln\lambda'$ are non-commensurate, that is $\f{\ln \lambda}{\ln \lambda'}\notin\mathbb Q$, $\text{Spec}(A)=\mathbb R_+$, and therefore $\mA_R$ becomes type III$_1$, per Theorem~\ref{q-Araki Woods type}. We could choose other quasi-free states for the bath fermions, and they will lead to $\text{Spec}(A)=\mathbb R_+$ in general, unless the state is fine-tuned. Therefore, we conclude that including more than one flavors of matter generally leads to a type III$_1$ boundary algebra $\mA_R$.

\subsection{Type Inheritance from the Fermion Bath}
There is an heuristic way to understand the type of the boundary algebra for hybrid chord DSSYK models. In most of the discussions above, we have treated $H$ and $M$ as operators acting on SYK fermions $\psi_i$ controlled by bath fermions $\chi_I$. Alternatively, we can also interpret them as operators acting on bath fermions controlled by SYK fermions. 

\begin{figure}[h]
    \centering
    \begin{subfigure}[b]{0.4\textwidth}
        \centering
        \includegraphics[width=\textwidth]{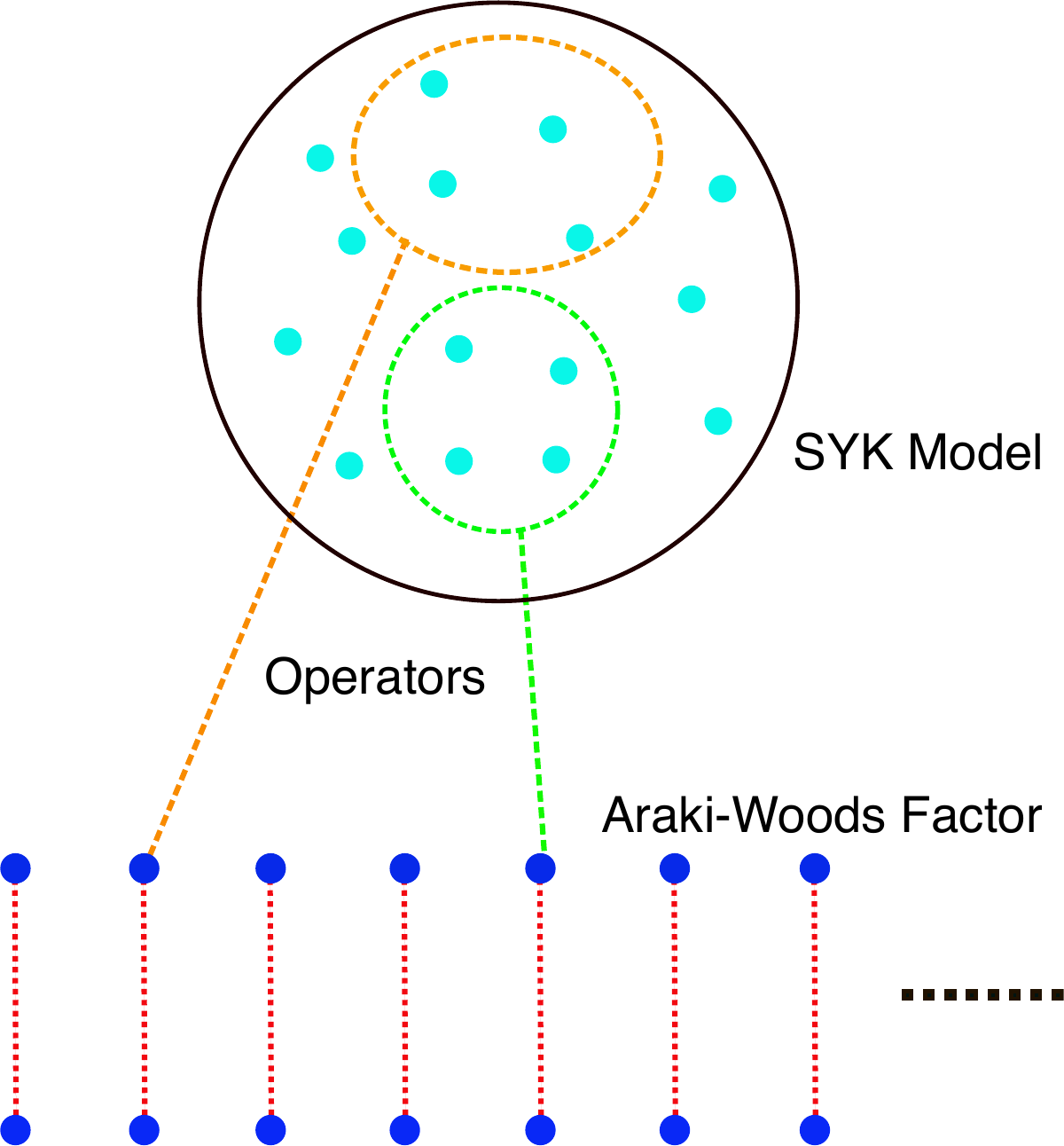}
        \label{1_py_1}
    \end{subfigure}
    \caption{Illustration of the coupling between the DSSYK model and the Araki-Woods factor. The type of the DSSYK algebra can be seen as inherited from that of the Araki-Woods factor.}
    \label{fig:inherited}
\end{figure}

To do this we first purify the mixed state for the bath fermions using Equation~\ref{bath_fermion_state}. Now $H$ and $M$ can be thought of as operators acting on half of this infinite chain of entangled fermion pairs, dialed by the SYK fermions. It is therefore natural to ask what is the type of the algebra consisting of all bounded operators acting on the half-chain. It turns out that this algebra is exactly the Araki-Woods factor~\cite{araki1968classification,Witten:2018zxz}.  A celebrated result is that the type of the Araki-Woods factor is uniquely determined by the entanglement spectrum, see Appendix~\ref{app:b}. For state $\ket{\Omega_B}$ the entanglement spectrum is given by 
\begin{equation}
    \{\bigg(\f{\lam_1}{\lam_0}\bigg)^n|n\in\mathbb Z\}
\end{equation}
By Equation~\ref{mixed_fermion_correlator} and the discussion below Equation~\ref{spectrum_A}, it is easy to see that $\f{\lam_1}{\lam_0}=\lam$. That is, the Araki-Woods factor consisting of bounded operators acting on the fermion half-chain is exactly of the same type as the corresponding q-Araki-Woods factor. Similarly, in the example with $\eta_I,\tilde \eta_I$ fermions discussed above, the state of the bath fermions we have chosen can be purified into $\ket{\Omega_B}\otimes\ket{\Omega_B'}$, where $\ket{\Omega'_B}$ is defined analogously to Equation~\ref{bath_fermion_state}, with $\chi$ fermions replaced by $\eta$ fermions and $\f{\lam_1'}{\lam_0'}=\lam'$. In this case the entanglement spectrum is given by 
\begin{equation}
    \{\bigg(\f{\lam_1}{\lam_0}\bigg)^m\bigg(\f{\lam_1'}{\lam_0'}\bigg)^n|m,n\in\mathbb Z\}
\end{equation}
Which is of type III$_1$ as far as the logarithms of the two factors are incommensurate, and again the type of the Araki-Woods factor and the corresponding q-Araki-Woods factor agree. Finally, if we take $\lam_0=\lam_1$, we restore the tracial case where both the Araki-Woods factor and the boundary algebra become type II$_1$. Therefore, we conclude that the type of the boundary algebra can be understood as being inherited from the Araki-Woods chain it couples to, which is illustrated in Figure~\ref{fig:inherited}.

The results above in turn suggests the perspective of entanglement wedge reconstruction for radiating blackholes~\cite{Almheiri:2019psf,Almheiri:2019hni,Penington:2019npb}. As explained in Section~\ref{section:3}, we can treat the system consisting of SYK fermions and the half of the Araki-Woods chain to which they couple as blackhole degrees of freedom, while the other half of the chain as Hawking radiation. From this perspective the boundary algebra $\mA_R$ describes the entanglement wedge of the boundary of the single-sided blackhole. The content of this entanglement wedge is known to be controlled by the entanglement structure between the blackhole and the Hawking radiation. Specifically, the entanglement spectrum determines the type of the boundary algebra, which can be understood as the algebraic version of the Page transition. In the discussion above we showed that the type of our boundary algebra is completely fixed by the entanglement spectrum with the radiation, which is in agreement with entanglement wedge reconstruction. Our formulation thus provides a way to model evaporating single-sided blackholes in DSSYK entangled with Hawking radiation with tunable entanglement spectra, which could be generalized to study Page curves in the DSSYK model. We will leave this for future works.

\section{Conclusion and Discussion}
\label{section:6}
In this paper we have discussed the double-scaling limit of a fermionic analog of the Yukawa-SYK model. We have shown that the chord diagrammatics is modified to include hybrid chords depending on the state of the bath fermions. We computed the correlation functions for the model and proved that $n$-point functions in this model can be in general computed in terms of up to $2n$-point functions in the ordinary DSSYK model, which can always be casted into a closed form. Interestingly, the boundary algebra is significantly modified in this case, as they are generally type III algebras with their types determined by the entanglement structure of the bath fermions, which we dub as type inheritance. 

These results raised more questions which we leave to future works. Firstly, Yukawa-SYK models generally involves a dynamical field coupled to the SYK model, in our case this requires introducing non-trivial dynamics for the bath fermions, such as a kinetic term, or more generally, interactions between bath fermions. We would like to understand how to analyze the double-scaled limit of the SYK model coupled to a dynamical bath, and specifically, whether they can be described by chord diagrammatics, and how boundary algebras get modified in this case. Secondly, the algebraic structure of the DSSYK model can be somewhat understood as a discrete version of the algebraic structure of JT gravity coupled to matter~\cite{Penington:2023dql,Kolchmeyer:2023gwa,Penington:2024sum}. It would be interesting to study the JT gravity version of our hybrid-chord DSSYK model. In the current paper we have seen that including hybrid chords does not change the structure of chord diagrams with only gravity chords, but it does change the structure of correlation functions. Based on this, we speculate that the JT gravity version would involve matter fields coupled to gravity in a modified way. It would be interesting to study whether this will change the type II$_\infty$ boundary algebras in JT gravity to type III ones. In fact, it has already been shown that we can go to type III$_1$ algebras in JT gravity by taking the semiclassical limit, that is to freeze the fluctuations of the background geometry~\cite{Gao:2024gky}. If it turns out that modifying the matter-gravity interaction can also change the type of the boundary algebra, then it could be asked what is the possible relationship between the two routes toward type III-ness. Another interesting question to study is whether we can simulate evaporating blackholes in the DSSYK model where the entanglement spectrum between the single-sided blackhole and the Hawking radiation evolves in time, which might lead to a Page curve. Finally, in this paper we have limited the computation of correlation functions to one and two-point functions. A natural next step to do is to compute the OTOC for this model, which amounts to compute crossing four-point functions in our model, or equivalently eight-point functions in the ordinary DSSYK model. Enumerating and evaluating all diagrams contributing to the OTOC will be very cumbersome but in principle doable (notice that we already have twelve diagrams for two-point functions, and the number grows at least factorially in $n$), and we expect that large language models (LLM) could be very helpful in doing this. With OTOC results we could then analyze how adding hybrid chords changes the Lyapunov exponents $\lam_L$ of the model.

\section*{Acknowledgment}
We thank Alexey Milekhin for providing many useful comments on the scratch of the paper, including suggesting the addition of the $G\S$ collective field calculation in Section~\ref{section:3}. We thank Thomas Faulkner, Ping Gao, Marc Klinger and Jiuci Xu for useful discussions. This material is based upon work supported by the U.S. National Science Foundation under Grant No. 2610025. We have used AI agents for literature search, verifying mathematical proofs and performing some of the calculations. In particular, Equation~\ref{noncross_kernel} and \ref{crossing_kernel} and part of the $G\S$ computation in Section~\ref{section:4} are derived using Claude Opus 5 by giving detailed instructions.

\bibliographystyle{JHEP}
\bibliography{biblio}

@article{Kourkoulou:2017zaj,
    author = "Kourkoulou, Ioanna and Maldacena, Juan",
    title = "{Pure states in the SYK model and nearly-$AdS_2$ gravity}",
    eprint = "1707.02325",
    archivePrefix = "arXiv",
    primaryClass = "hep-th",
    month = "7",
    year = "2017"
}

@article{Witten:2018zxz,
    author = "Witten, Edward",
    title = "{APS Medal for Exceptional Achievement in Research: Invited article on entanglement properties of quantum field theory}",
    eprint = "1803.04993",
    archivePrefix = "arXiv",
    primaryClass = "hep-th",
    doi = "10.1103/RevModPhys.90.045003",
    journal = "Rev. Mod. Phys.",
    volume = "90",
    number = "4",
    pages = "045003",
    year = "2018"
}

@article{Leutheusser:2022bgi,
    author = "Leutheusser, Sam and Liu, Hong",
    title = "{Subregion-subalgebra duality: Emergence of space and time in holography}",
    eprint = "2212.13266",
    archivePrefix = "arXiv",
    primaryClass = "hep-th",
    doi = "10.1103/PhysRevD.111.066021",
    journal = "Phys. Rev. D",
    volume = "111",
    number = "6",
    pages = "066021",
    year = "2025"
}

@article{Leutheusser:2021frk,
    author = "Leutheusser, Samuel Aaron Wehlau and Liu, Hong",
    title = "{Emergent Times in Holographic Duality}",
    eprint = "2112.12156",
    archivePrefix = "arXiv",
    primaryClass = "hep-th",
    reportNumber = "MIT-CTP/5382",
    doi = "10.1103/PhysRevD.108.086020",
    journal = "Phys. Rev. D",
    volume = "108",
    number = "8",
    pages = "086020",
    year = "2023"
}

@article{Lin:2022rbf,
    author = "Lin, Henry W.",
    title = "{The bulk Hilbert space of double scaled SYK}",
    eprint = "2208.07032",
    archivePrefix = "arXiv",
    primaryClass = "hep-th",
    doi = "10.1007/JHEP11(2022)060",
    journal = "JHEP",
    volume = "11",
    pages = "060",
    year = "2022"
}

@article{Xu:2024hoc,
    author = "Xu, Jiuci",
    title = "{Von Neumann Algebras in Double-Scaled SYK}",
    eprint = "2403.09021",
    archivePrefix = "arXiv",
    primaryClass = "hep-th",
    month = "3",
    year = "2024"
}

@article{Berkooz:2018qkz,
    author = "Berkooz, Micha and Narayan, Prithvi and Simon, Joan",
    title = "{Chord diagrams, exact correlators in spin glasses and black hole bulk reconstruction}",
    eprint = "1806.04380",
    archivePrefix = "arXiv",
    primaryClass = "hep-th",
    doi = "10.1007/JHEP08(2018)192",
    journal = "JHEP",
    volume = "08",
    pages = "192",
    year = "2018"
}

@article{Berkooz:2018jqr,
    author = "Berkooz, Micha and Isachenkov, Mikhail and Narovlansky, Vladimir and Torrents, Genis",
    title = "{Towards a full solution of the large N double-scaled SYK model}",
    eprint = "1811.02584",
    archivePrefix = "arXiv",
    primaryClass = "hep-th",
    doi = "10.1007/JHEP03(2019)079",
    journal = "JHEP",
    volume = "03",
    pages = "079",
    year = "2019"
}

@article{Berkooz:2020xne,
    author = "Berkooz, Micha and Brukner, Nadav and Narovlansky, Vladimir and Raz, Amir",
    title = "{The double scaled limit of Super--Symmetric SYK models}",
    eprint = "2003.04405",
    archivePrefix = "arXiv",
    primaryClass = "hep-th",
    doi = "10.1007/JHEP12(2020)110",
    journal = "JHEP",
    volume = "12",
    pages = "110",
    year = "2020"
}

@article{Berkooz:2020uly,
    author = "Berkooz, Micha and Narovlansky, Vladimir and Raj, Himanshu",
    title = "{Complex Sachdev-Ye-Kitaev model in the double scaling limit}",
    eprint = "2006.13983",
    archivePrefix = "arXiv",
    primaryClass = "hep-th",
    doi = "10.1007/JHEP02(2021)113",
    journal = "JHEP",
    volume = "02",
    pages = "113",
    year = "2021"
}

@article{Berkooz:2020fvm,
    author = "Berkooz, Micha and Brukner, Nadav and Narovlansky, Vladimir and Raz, Amir",
    title = "{Multi-trace correlators in the SYK model and non-geometric wormholes}",
    eprint = "2104.03336",
    archivePrefix = "arXiv",
    primaryClass = "hep-th",
    doi = "10.1007/JHEP09(2021)196",
    journal = "JHEP",
    volume = "21",
    pages = "196",
    year = "2020"
}

@article{Berkooz:2024lgq,
    author = "Berkooz, Micha and Mamroud, Ohad",
    title = "{A cordial introduction to double scaled SYK}",
    eprint = "2407.09396",
    archivePrefix = "arXiv",
    primaryClass = "hep-th",
    doi = "10.1088/1361-6633/ada889",
    journal = "Rept. Prog. Phys.",
    volume = "88",
    number = "3",
    pages = "036001",
    year = "2025"
}

@article{Blommaert:2024ymv,
    author = "Blommaert, Andreas and Mertens, Thomas G. and Papalini, Jacopo",
    title = "{The dilaton gravity hologram of double-scaled SYK}",
    eprint = "2404.03535",
    archivePrefix = "arXiv",
    primaryClass = "hep-th",
    doi = "10.1007/JHEP06(2025)050",
    journal = "JHEP",
    volume = "06",
    pages = "050",
    year = "2025"
}

@article{Blommaert:2023wad,
    author = "Blommaert, Andreas and Mertens, Thomas G. and Yao, Shunyu",
    title = "{The q-Schwarzian and Liouville gravity}",
    eprint = "2312.00871",
    archivePrefix = "arXiv",
    primaryClass = "hep-th",
    doi = "10.1007/JHEP11(2024)054",
    journal = "JHEP",
    volume = "11",
    pages = "054",
    year = "2024"
}

@article{Blommaert:2023opb,
    author = "Blommaert, Andreas and Mertens, Thomas G. and Yao, Shunyu",
    title = "{Dynamical actions and q-representation theory for double-scaled SYK}",
    eprint = "2306.00941",
    archivePrefix = "arXiv",
    primaryClass = "hep-th",
    doi = "10.1007/JHEP02(2024)067",
    journal = "JHEP",
    volume = "02",
    pages = "067",
    year = "2024"
}

@article{Maldacena:2016upp,
    author = "Maldacena, Juan and Stanford, Douglas and Yang, Zhenbin",
    title = "{Conformal symmetry and its breaking in two dimensional Nearly Anti-de-Sitter space}",
    eprint = "1606.01857",
    archivePrefix = "arXiv",
    primaryClass = "hep-th",
    doi = "10.1093/ptep/ptw124",
    journal = "PTEP",
    volume = "2016",
    number = "12",
    pages = "12C104",
    year = "2016"
}

@article{Lin:2023trc,
    author = "Lin, Henry W. and Stanford, Douglas",
    title = "{A symmetry algebra in double-scaled SYK}",
    eprint = "2307.15725",
    archivePrefix = "arXiv",
    primaryClass = "hep-th",
    doi = "10.21468/SciPostPhys.15.6.234",
    journal = "SciPost Phys.",
    volume = "15",
    number = "6",
    pages = "234",
    year = "2023"
}

@article{bozejko1991example,
  title={An example of a generalized Brownian motion},
  author={Bo{\.z}ejko, Marek and Speicher, Roland},
  journal={Communications in Mathematical Physics},
  volume={137},
  pages={519--531},
  year={1991},
  publisher={Springer}
}

@article{Bozejko1994,
author = {Bozejko, Marek and Speicher, Roland},
journal = {Mathematische Annalen},
number = {1},
pages = {97-120},
title = {Completely positive maps on Coxeter groups, deformed commutation relations, and operator spaces.},
url = {http://eudml.org/doc/165244},
volume = {300},
year = {1994},
}

@article{bozejko1997q,
  title={q-Gaussian processes: non-commutative and classical aspects},
  author={Bo{\.z}ejko, Marek and K{\"u}mmerer, Burkhard and Speicher, Roland},
  journal={Communications in Mathematical Physics},
  volume={185},
  number={1},
  pages={129--154},
  year={1997},
  publisher={Springer}
}

@article{bozejko2017fock,
  title={Fock representations of Q-deformed commutation relations},
  author={Bo{\.z}ejko, Marek and Lytvynov, Eugene and Wysocza{\'n}ski, Janusz},
  journal={Journal of Mathematical Physics},
  volume={58},
  number={7},
  year={2017},
  publisher={AIP Publishing}
}

@article{Ricard2003FactorialityOQ,
  title={Factoriality of q-Gaussian von Neumann Algebras},
  author={{\'E}ric Ricard},
  journal={Communications in Mathematical Physics},
  year={2003},
  volume={257},
  pages={659-665},
  url={https://api.semanticscholar.org/CorpusID:18099124}
}

@article{skalski2018remarks,
  title={Remarks on factoriality and $q$-deformations},
  author={Skalski, Adam and Wang, Simeng},
  journal={Proceedings of the American Mathematical Society},
  volume={146},
  number={9},
  pages={3813--3823},
  year={2018}
}

@article{speicher1993generalized,
  title={Generalized statistics of macroscopic fields},
  author={Speicher, Roland},
  journal={letters in mathematical physics},
  volume={27},
  pages={97--104},
  year={1993},
  publisher={Springer}
}

@article{Sorce:2023fdx,
    author = "Sorce, Jonathan",
    title = "{Notes on the type classification of von Neumann algebras}",
    eprint = "2302.01958",
    archivePrefix = "arXiv",
    primaryClass = "hep-th",
    reportNumber = "MIT-CTP/5527",
    doi = "10.1142/S0129055X24300024",
    journal = "Rev. Math. Phys.",
    volume = "36",
    number = "02",
    pages = "2430002",
    year = "2024"
}

@article{Penington:2019npb,
    author = "Penington, Geoffrey",
    title = "{Entanglement Wedge Reconstruction and the Information Paradox}",
    eprint = "1905.08255",
    archivePrefix = "arXiv",
    primaryClass = "hep-th",
    doi = "10.1007/JHEP09(2020)002",
    journal = "JHEP",
    volume = "09",
    pages = "002",
    year = "2020"
}

@article{Gao:2024gky,
    author = "Gao, Ping",
    title = "{Modular flow in JT gravity and entanglement wedge reconstruction}",
    eprint = "2402.18655",
    archivePrefix = "arXiv",
    primaryClass = "hep-th",
    doi = "10.1007/JHEP06(2024)151",
    journal = "JHEP",
    volume = "06",
    pages = "151",
    year = "2024"
}

@article{Almheiri:2019psf,
    author = "Almheiri, Ahmed and Engelhardt, Netta and Marolf, Donald and Maxfield, Henry",
    title = "{The entropy of bulk quantum fields and the entanglement wedge of an evaporating black hole}",
    eprint = "1905.08762",
    archivePrefix = "arXiv",
    primaryClass = "hep-th",
    doi = "10.1007/JHEP12(2019)063",
    journal = "JHEP",
    volume = "12",
    pages = "063",
    year = "2019"
}

@article{Kolchmeyer:2023gwa,
    author = "Kolchmeyer, David K.",
    title = "{von Neumann algebras in JT gravity}",
    eprint = "2303.04701",
    archivePrefix = "arXiv",
    primaryClass = "hep-th",
    doi = "10.1007/JHEP06(2023)067",
    journal = "JHEP",
    volume = "06",
    pages = "067",
    year = "2023"
}

@article{Penington:2023dql,
    author = "Penington, Geoff and Witten, Edward",
    title = "{Algebras and States in JT Gravity}",
    eprint = "2301.07257",
    archivePrefix = "arXiv",
    primaryClass = "hep-th",
    month = "1",
    year = "2023"
}

@article{Penington:2024sum,
    author = "Penington, Geoff and Witten, Edward",
    title = "{Algebras and states in super-JT gravity}",
    eprint = "2412.15549",
    archivePrefix = "arXiv",
    primaryClass = "hep-th",
    month = "12",
    year = "2024"
}

@article{Penington:2019kki,
    author = "Penington, Geoff and Shenker, Stephen H. and Stanford, Douglas and Yang, Zhenbin",
    title = "{Replica wormholes and the black hole interior}",
    eprint = "1911.11977",
    archivePrefix = "arXiv",
    primaryClass = "hep-th",
    doi = "10.1007/JHEP03(2022)205",
    journal = "JHEP",
    volume = "03",
    pages = "205",
    year = "2022"
}

@article{Engelhardt:2023xer,
    author = "Engelhardt, Netta and Liu, Hong",
    title = "{Algebraic ER=EPR and complexity transfer}",
    eprint = "2311.04281",
    archivePrefix = "arXiv",
    primaryClass = "hep-th",
    reportNumber = "MIT-CTP/5607",
    doi = "10.1007/JHEP07(2024)013",
    journal = "JHEP",
    volume = "07",
    pages = "013",
    year = "2024"
}

@book{takesaki2003theory,
  title={Theory of operator algebras II},
  author={Takesaki, Masamichi and others},
  volume={125},
  year={2003},
  publisher={Springer}
}

@article{Sachdev:1992fk,
    author = "Sachdev, Subir and Ye, Jinwu",
    title = "{Gapless spin fluid ground state in a random, quantum Heisenberg magnet}",
    eprint = "cond-mat/9212030",
    archivePrefix = "arXiv",
    reportNumber = "PRINT-93-0077",
    doi = "10.1103/PhysRevLett.70.3339",
    journal = "Phys. Rev. Lett.",
    volume = "70",
    pages = "3339",
    year = "1993"
}

@misc{kitaev2015simple,
  author       = {Kitaev, Alexei},
  title        = {A Simple Model of Quantum Holography},
  howpublished = {\url{http://online.kitp.ucsb.edu/online/entangled15/kitaev/}, 
                  \url{http://online.kitp.ucsb.edu/online/entangled15/kitaev2/}},
  note         = {Talks at KITP, April and May 2015},
  year         = {2015}
}

@article{Almheiri:2014cka,
    author = "Almheiri, Ahmed and Polchinski, Joseph",
    title = "{Models of AdS$_{2}$ backreaction and holography}",
    eprint = "1402.6334",
    archivePrefix = "arXiv",
    primaryClass = "hep-th",
    doi = "10.1007/JHEP11(2015)014",
    journal = "JHEP",
    volume = "11",
    pages = "014",
    year = "2015"
}

@article{Jensen:2016pah,
    author = "Jensen, Kristan",
    title = "{Chaos in AdS$_2$ Holography}",
    eprint = "1605.06098",
    archivePrefix = "arXiv",
    primaryClass = "hep-th",
    doi = "10.1103/PhysRevLett.117.111601",
    journal = "Phys. Rev. Lett.",
    volume = "117",
    number = "11",
    pages = "111601",
    year = "2016"
}

@article{Maldacena:2016hyu,
    author = "Maldacena, Juan and Stanford, Douglas",
    title = "{Remarks on the Sachdev-Ye-Kitaev model}",
    eprint = "1604.07818",
    archivePrefix = "arXiv",
    primaryClass = "hep-th",
    doi = "10.1103/PhysRevD.94.106002",
    journal = "Phys. Rev. D",
    volume = "94",
    number = "10",
    pages = "106002",
    year = "2016"
}

@article{Sachdev:2010um,
    author = "Sachdev, Subir",
    title = "{Holographic metals and the fractionalized Fermi liquid}",
    eprint = "1006.3794",
    archivePrefix = "arXiv",
    primaryClass = "hep-th",
    doi = "10.1103/PhysRevLett.105.151602",
    journal = "Phys. Rev. Lett.",
    volume = "105",
    pages = "151602",
    year = "2010"
}

@article{Polchinski:2016xgd,
    author = "Polchinski, Joseph and Rosenhaus, Vladimir",
    title = "{The Spectrum in the Sachdev-Ye-Kitaev Model}",
    eprint = "1601.06768",
    archivePrefix = "arXiv",
    primaryClass = "hep-th",
    doi = "10.1007/JHEP04(2016)001",
    journal = "JHEP",
    volume = "04",
    pages = "001",
    year = "2016"
}

@article{Witten:2021unn,
    author = "Witten, Edward",
    title = "{Gravity and the crossed product}",
    eprint = "2112.12828",
    archivePrefix = "arXiv",
    primaryClass = "hep-th",
    doi = "10.1007/JHEP10(2022)008",
    journal = "JHEP",
    volume = "10",
    pages = "008",
    year = "2022"
}

@article{Chandrasekaran:2022eqq,
    author = "Chandrasekaran, Venkatesa and Penington, Geoff and Witten, Edward",
    title = "{Large N algebras and generalized entropy}",
    eprint = "2209.10454",
    archivePrefix = "arXiv",
    primaryClass = "hep-th",
    doi = "10.1007/JHEP04(2023)009",
    journal = "JHEP",
    volume = "04",
    pages = "009",
    year = "2023"
}

@article{Chandrasekaran:2022cip,
    author = "Chandrasekaran, Venkatesa and Longo, Roberto and Penington, Geoff and Witten, Edward",
    title = "{An algebra of observables for de Sitter space}",
    eprint = "2206.10780",
    archivePrefix = "arXiv",
    primaryClass = "hep-th",
    doi = "10.1007/JHEP02(2023)082",
    journal = "JHEP",
    volume = "02",
    pages = "082",
    year = "2023"
}

@article{Leutheusser:2021qhd,
    author = "Leutheusser, Samuel and Liu, Hong",
    title = "{Causal connectability between quantum systems and the black hole interior in holographic duality}",
    eprint = "2110.05497",
    archivePrefix = "arXiv",
    primaryClass = "hep-th",
    reportNumber = "MIT-CTP/5335",
    doi = "10.1103/PhysRevD.108.086019",
    journal = "Phys. Rev. D",
    volume = "108",
    number = "8",
    pages = "086019",
    year = "2023"
}

@article{Engelhardt:2025bxy,
    author = "Engelhardt, Netta and Liu, Hong",
    title = "{The Making of von Neumann Algebras from Bulk Focusing}",
    eprint = "2509.05413",
    archivePrefix = "arXiv",
    primaryClass = "hep-th",
    month = "9",
    year = "2025"
}

@article{Liu:2025cml,
    author = "Liu, Hong",
    title = "{Towards a holographic description of closed universes}",
    eprint = "2509.14327",
    archivePrefix = "arXiv",
    primaryClass = "hep-th",
    reportNumber = "MIT-CTP/5923",
    month = "9",
    year = "2025"
}

@article{Kudler-Flam:2025cki,
    author = "Kudler-Flam, Jonah and Witten, Edward",
    title = "{Emergent Mixed States for Baby Universes and Black Holes}",
    eprint = "2510.06376",
    archivePrefix = "arXiv",
    primaryClass = "hep-th",
    month = "10",
    year = "2025"
}

@article{Gesteau:2024rpt,
    author = "Gesteau, Elliott and Liu, Hong",
    title = "{Toward stringy horizons}",
    eprint = "2408.12642",
    archivePrefix = "arXiv",
    primaryClass = "hep-th",
    reportNumber = "MIT-CTP/5751",
    month = "8",
    year = "2024"
}

@article{Blommaert:2025avl,
    author = "Blommaert, Andreas and Levine, Adam and Mertens, Thomas G. and Papalini, Jacopo and Parmentier, Klaas",
    title = "{Wormholes, branes and finite matrices in sine dilaton gravity}",
    eprint = "2501.17091",
    archivePrefix = "arXiv",
    primaryClass = "hep-th",
    doi = "10.1007/JHEP09(2025)123",
    journal = "JHEP",
    volume = "09",
    pages = "123",
    year = "2025"
}

@article{Blommaert:2025eps,
    author = "Blommaert, Andreas and Tietto, Damiano and Verlinde, Herman",
    title = "{SYK collective field theory as complex Liouville gravity}",
    eprint = "2509.18462",
    archivePrefix = "arXiv",
    primaryClass = "hep-th",
    month = "9",
    year = "2025"
}

@book{takesaki2001theory,
  author    = {Takesaki, Masamichi},
  title     = {Theory of Operator Algebras {I}},
  publisher = {Springer-Verlag},
  address   = {Berlin Heidelberg New York},
  year      = {2002},
  series    = {Encyclopaedia of Mathematical Sciences},
  volume    = {124},
  isbn      = {978-3-540-42248-8}
}

@article{Berkooz:2022mfk,
    author = "Berkooz, Micha and Isachenkov, Misha and Isachenkov, Mikhail and Narayan, Prithvi and Narovlansky, Vladimir",
    title = "{Quantum groups, non-commutative AdS$_{2}$, and chords in the double-scaled SYK model}",
    eprint = "2212.13668",
    archivePrefix = "arXiv",
    primaryClass = "hep-th",
    doi = "10.1007/JHEP08(2023)076",
    journal = "JHEP",
    volume = "08",
    pages = "076",
    year = "2023"
}

@article{araki1968classification,
  title={A classification of factors},
  author={Araki, Huzihiro and EJ, Woods},
  journal={Publications of the Research Institute for Mathematical Sciences, Kyoto University. Ser. A},
  volume={4},
  number={1},
  pages={51--130},
  year={1968},
  publisher={Research Institute forMathematical Sciences}
}

@article{hiai2003q,
  title={q-deformed Araki-Woods algebras},
  author={Hiai, Fumio},
  journal={Operator algebras and mathematical physics (Constanta, 2001)},
  volume={169},
  pages={202},
  year={2003}
}

@article{nou2006asymptotic,
  title={Asymptotic matricial models and QWEP property for q-Araki--Woods algebras},
  author={Nou, Alexandre},
  journal={Journal of Functional Analysis},
  volume={232},
  number={2},
  pages={295--327},
  year={2006},
  publisher={Elsevier}
}

@article{bikram2017generator,
  title={Generator masas in q-deformed Araki--Woods von Neumann algebras and factoriality},
  author={Bikram, Panchugopal and Mukherjee, Kunal},
  journal={Journal of Functional Analysis},
  volume={273},
  number={4},
  pages={1443--1478},
  year={2017},
  publisher={Elsevier}
}

@article{bikram2022commutants,
  title={On the Commutants of Generators of $ q $-Deformed Araki--Woods von Neumann Algebras},
  author={Bikram, Panchugopal and Mukherjee, Kunal},
  journal={Publications of the Research Institute for Mathematical Sciences},
  volume={58},
  number={3},
  pages={451--471},
  year={2022}
}

@article{bikram2023factoriality,
  title={On the Factoriality of q-Deformed Araki-Woods von Neumann Algebras: P. Bikram, K. Mukherjee, {\'E}. Ricard, S. Wang},
  author={Bikram, Panchugopal and Mukherjee, Kunal and Ricard, {\'E}ric and Wang, Simeng},
  journal={Communications in Mathematical Physics},
  volume={398},
  number={2},
  pages={797--821},
  year={2023},
  publisher={Springer}
}

@article{kumar2023full,
  title={Full Solution of the Factoriality Question for q-Araki-Woods von Neumann Algebras Via Conjugate Variables: M. Kumar, A. Skalski, M. Wasilewski},
  author={Kumar, Manish and Skalski, Adam and Wasilewski, Mateusz},
  journal={Communications in Mathematical Physics},
  volume={402},
  number={1},
  pages={157--167},
  year={2023},
  publisher={Springer}
}

@article{kumar2024fullness,
  title={Fullness of q q-Araki-Woods factors},
  author={Kumar, Manish and Wang, Simeng},
  journal={Journal of the London Mathematical Society},
  volume={110},
  number={4},
  pages={e12989},
  year={2024},
  publisher={Wiley Online Library}
}

@article{houdayer2020connes,
  title={Connes' bicentralizer problem for q-deformed Araki--Woods algebras},
  author={Houdayer, Cyril and Isono, Yusuke},
  journal={Bulletin of the London Mathematical Society},
  volume={52},
  number={6},
  pages={1010--1023},
  year={2020},
  publisher={Wiley Online Library}
}

@article{bikram2023mixed,
  title={Mixed $ q $-deformed Araki--Woods von Neumann algebras},
  author={Bikram, Panchugopal and Kumar, Rahul and Mukherjee, Kunal},
  journal={Journal of Noncommutative Geometry},
  volume={17},
  number={4},
  pages={1231--1297},
  year={2023}
}

@article{kumar2023conjugate,
  title={Conjugate variables approach to mixedq-Araki--Woods algebras: Factoriality and non-injectivity},
  author={Kumar, Manish},
  journal={Journal of Mathematical Physics},
  volume={64},
  number={9},
  year={2023},
  publisher={AIP Publishing}
}

@article{ding2026structural,
  title={Structural and Non-isomorphism results for q-Araki-Woods factors},
  author={Ding, Changying and Tan, Hui},
  journal={Journal of Functional Analysis},
  pages={111541},
  year={2026},
  publisher={Elsevier}
}

@article{Cao:2025pir,
    author = "Cao, Xuchen and Gao, Ping",
    title = "{Single-sided black holes in double-scaled SYK model and no man{\textquoteright}s island}",
    eprint = "2511.01978",
    archivePrefix = "arXiv",
    primaryClass = "hep-th",
    doi = "10.1007/JHEP07(2026)104",
    journal = "JHEP",
    volume = "07",
    pages = "104",
    year = "2026"
}

@article{Rajgadia:2026ask,
    author = "Rajgadia, Harshit and Xu, Jiuci",
    title = "{Emergent states and algebras from the double-scaling limit of pure states in SYK}",
    eprint = "2604.14387",
    archivePrefix = "arXiv",
    primaryClass = "hep-th",
    doi = "10.1007/JHEP09(2026)263",
    journal = "JHEP",
    volume = "09",
    pages = "263",
    year = "2026"
}

@article{Boruch:2023bte,
    author = "Boruch, Jan and Lin, Henry W. and Yan, Cynthia",
    title = "{Exploring supersymmetric wormholes in $ \mathcal{N} $ = 2 SYK with chords}",
    eprint = "2308.16283",
    archivePrefix = "arXiv",
    primaryClass = "hep-th",
    doi = "10.1007/JHEP12(2023)151",
    journal = "JHEP",
    volume = "12",
    pages = "151",
    year = "2023"
}

@article{Narayan:2023wlk,
    author = "Narayan, Prithvi and S, Swathi T.",
    title = "{SYK Model with global symmetries in the double scaling limit}",
    eprint = "2302.11882",
    archivePrefix = "arXiv",
    primaryClass = "hep-th",
    doi = "10.1007/JHEP05(2023)083",
    journal = "JHEP",
    volume = "05",
    pages = "083",
    year = "2023"
}

@article{Cao:2025els,
    author = "Cao, Xuchen and Faulkner, Thomas and Wang, Zhencheng",
    title = "{Gravitational Algebras with Two Areas}",
    eprint = "2512.04435",
    archivePrefix = "arXiv",
    primaryClass = "hep-th",
    month = "12",
    year = "2025"
}

@article{Kudler-Flam:2026nzz,
    author = "Kudler-Flam, Jonah and Witten, Edward",
    title = "{Wormholes and Averaging over N}",
    eprint = "2605.15180",
    archivePrefix = "arXiv",
    primaryClass = "hep-th",
    month = "5",
    year = "2026"
}

@article{Liu:2026fnd,
    author = "Liu, Hong",
    title = "{Ramp, Plateau, and Wormholes without Averaging, and Hyper-non-perturbative Structures in Gravity}",
    eprint = "2608.02743",
    archivePrefix = "arXiv",
    primaryClass = "hep-th",
    reportNumber = "MIT-CTP/6074",
    month = "8",
    year = "2026"
}

@article{Klinger:2025tvg,
    author = "Klinger, Marc",
    title = "{A Theory of Backgrounds and Background Independence}",
    eprint = "2512.05043",
    archivePrefix = "arXiv",
    primaryClass = "hep-th",
    month = "12",
    year = "2025"
}

@article{Klinger:2026tws,
    author = "Klinger, Marc S. and Kudler-Flam, Jonah and Satishchandran, Gautam",
    title = "{Generalized black hole entropy is von Neumann entropy. II. The complete symmetry group and edge modes}",
    eprint = "2601.07910",
    archivePrefix = "arXiv",
    primaryClass = "hep-th",
    doi = "10.1103/tb6y-lsfv",
    journal = "Phys. Rev. D",
    volume = "114",
    number = "6",
    pages = "065010",
    year = "2026"
}

@article{Klinger:2026kqj,
    author = "Klinger, Marc S.",
    title = "{How to have your wormholes and factorize, too}",
    eprint = "2602.15120",
    archivePrefix = "arXiv",
    primaryClass = "hep-th",
    month = "2",
    year = "2026"
}

@article{Klinger:2026dhz,
    author = "Klinger, Marc S.",
    title = "{Toward a Unique Filter for the Gravitational Path Integral}",
    eprint = "2609.20697",
    archivePrefix = "arXiv",
    primaryClass = "hep-th",
    month = "9",
    year = "2026"
}

@article{Chandrasekaran:2026uzk,
    author = "Chandrasekaran, Venkatesa",
    title = "{An algebraic quantization of gravity from the null cone}",
    eprint = "2611.34924",
    archivePrefix = "arXiv",
    primaryClass = "hep-th",
    month = "11",
    year = "2026"
}

@article{Esterlis:2019ola,
    author = {Esterlis, Ilya and Schmalian, J{\"o}rg},
    title = "{Cooper pairing of incoherent electrons: an electron-phonon version of the Sachdev-Ye-Kitaev model}",
    eprint = "1906.04747",
    archivePrefix = "arXiv",
    primaryClass = "cond-mat.str-el",
    doi = "10.1103/PhysRevB.100.115132",
    journal = "Phys. Rev. B",
    volume = "100",
    number = "11",
    pages = "115132",
    year = "2019"
}

@article{Wang:2019bpd,
    author = "Wang, Yuxuan",
    title = "{Solvable Strong-coupling Quantum Dot Model with a Non-Fermi-liquid Pairing Transition}",
    eprint = "1904.07240",
    archivePrefix = "arXiv",
    primaryClass = "cond-mat.str-el",
    doi = "10.1103/PhysRevLett.124.017002",
    journal = "Phys. Rev. Lett.",
    volume = "124",
    number = "1",
    pages = "017002",
    year = "2020"
}

@article{hauck2020eliashberg,
  title={Eliashberg equations for an electron--phonon version of the Sachdev--Ye--Kitaev model: Pair breaking in non-Fermi liquid superconductors},
  author={Hauck, Daniel and Klug, Markus J and Esterlis, Ilya and Schmalian, J{\"o}rg},
  journal={Annals of Physics},
  volume={417},
  pages={168120},
  year={2020},
  publisher={Elsevier}
}

@article{Wang:2020dtj,
    author = "Wang, Yuxuan and Chubukov, Andrey V.",
    title = "{Quantum Phase Transition in the Yukawa-SYK Model}",
    eprint = "2005.07205",
    archivePrefix = "arXiv",
    primaryClass = "cond-mat.str-el",
    doi = "10.1103/PhysRevResearch.2.033084",
    journal = "Phys. Rev. Res.",
    volume = "2",
    number = "3",
    pages = "033084",
    year = "2020"
}

@article{Pan:2020mqy,
    author = "Pan, Gaopei and Wang, Wei and Davis, Andrew and Wang, Yuxuan and Meng, Zi Yang",
    title = "{Yukawa-SYK model and self-tuned quantum criticality}",
    eprint = "2001.06586",
    archivePrefix = "arXiv",
    primaryClass = "cond-mat.str-el",
    doi = "10.1103/PhysRevResearch.3.013250",
    journal = "Phys. Rev. Res.",
    volume = "3",
    number = "1",
    pages = "013250",
    year = "2021"
}

@article{Classen:2021vyp,
    author = "Classen, Laura and Chubukov, Andrey",
    title = "{Superconductivity of incoherent electrons in the Yukawa Sachdev-Ye-Kitaev model}",
    eprint = "2106.12078",
    archivePrefix = "arXiv",
    primaryClass = "cond-mat.str-el",
    doi = "10.1103/PhysRevB.104.125120",
    journal = "Phys. Rev. B",
    volume = "104",
    number = "12",
    pages = "125120",
    year = "2021"
}

@article{Davis:2022iqi,
    author = "Davis, Andrew and Wang, Yuxuan",
    title = "{Quantum chaos and phase transition in the Yukawa{\textendash}Sachdev-Ye-Kitaev model}",
    eprint = "2212.03265",
    archivePrefix = "arXiv",
    primaryClass = "cond-mat.str-el",
    doi = "10.1103/PhysRevB.107.205122",
    journal = "Phys. Rev. B",
    volume = "107",
    number = "20",
    pages = "205122",
    year = "2023"
}

@article{Choi:2021hvi,
    author = "Choi, Wonjune and Tavakol, Omid and Kim, Yong Baek",
    title = "{Pairing instabilities of the Yukawa-SYK models with controlled fermion incoherence}",
    eprint = "2110.02968",
    archivePrefix = "arXiv",
    primaryClass = "cond-mat.str-el",
    doi = "10.21468/SciPostPhys.12.5.151",
    journal = "SciPost Phys.",
    volume = "12",
    number = "5",
    pages = "151",
    year = "2022"
}

@article{Esterlis:2025lud,
    author = "Esterlis, Ilya and Schmalian, Joerg",
    title = "{Quantum Critical Eliashberg Theory}",
    eprint = "2506.11952",
    archivePrefix = "arXiv",
    primaryClass = "cond-mat.str-el",
    doi = "10.1146/annurev-conmatphys-032822-042856",
    journal = "Ann. Rev. Condensed Matter Phys.",
    volume = "17",
    number = "1",
    pages = "419--448",
    year = "2026"
}

@article{Fu:2016vas,
    author = "Fu, Wenbo and Gaiotto, Davide and Maldacena, Juan and Sachdev, Subir",
    title = "{Supersymmetric Sachdev-Ye-Kitaev models}",
    eprint = "1610.08917",
    archivePrefix = "arXiv",
    primaryClass = "hep-th",
    doi = "10.1103/PhysRevD.95.026009",
    journal = "Phys. Rev. D",
    volume = "95",
    number = "2",
    pages = "026009",
    year = "2017",
    note = "[Addendum: Phys.Rev.D 95, 069904 (2017)]"
}

@article{Marcus:2018tsr,
    author = "Marcus, Eric and Vandoren, Stefan",
    title = "{A new class of SYK-like models with maximal chaos}",
    eprint = "1808.01190",
    archivePrefix = "arXiv",
    primaryClass = "hep-th",
    doi = "10.1007/JHEP01(2019)166",
    journal = "JHEP",
    volume = "01",
    pages = "166",
    year = "2019"
}

@article{Biggs:2023mfn,
    author = "Biggs, Anna and Maldacena, Juan and Narovlansky, Vladimir",
    title = "{A supersymmetric SYK model with a curious low energy behavior}",
    eprint = "2309.08818",
    archivePrefix = "arXiv",
    primaryClass = "hep-th",
    doi = "10.1007/JHEP08(2024)124",
    journal = "JHEP",
    volume = "08",
    pages = "124",
    year = "2024"
}

@article{Almheiri:2019hni,
    author = "Almheiri, Ahmed and Mahajan, Raghu and Maldacena, Juan and Zhao, Ying",
    title = "{The Page curve of Hawking radiation from semiclassical geometry}",
    eprint = "1908.10996",
    archivePrefix = "arXiv",
    primaryClass = "hep-th",
    doi = "10.1007/JHEP03(2020)149",
    journal = "JHEP",
    volume = "03",
    pages = "149",
    year = "2020"
}
\begin{appendix}
\section{Details of Two-Point Functions with Hybrid Chords}\label{app:a}
In this appendix we include details of the computation of two-point functions with hybrid chords, namely.
\begin{equation}
    G_2(\beta_1,\beta_2,\beta_3)=\expval{\Tr_\psi (e^{\b_1H}Me^{\b_2H}Me^{\b_3H})}
\end{equation}
Among the twelve contractions in Figure~\ref{fig:two_pt_function}, contractions a, c, d, e, f, h, j, k are computed as uncrossing four-point functions, while contractions b, g, i, l are crossing four-point functions. 

We start from evaluating the non-crossing diagrams. For diagram $(a)$, the thermal circle is divided into five intervals, which we label as $k_{1,2,3,4,5}$. Substituting into Equation~\ref{non_crossing}, we have 
\begin{equation}
    (a)=\frac{\theta^2}{E_0^2}\int_0^\pi d\mu_n(\theta_i) K_a(\beta_i)
\end{equation}
where 
\begin{align}
    K_a(\beta_i)=&-\sum_{k_1,\dots,k_5=0}^{\infty} x_1^{k_3}x_2^{k_2+k_4}x_3^{k_1+k_5}
    \frac{\beta_1^{k_1+k_2+k_3+2}}{(k_1+k_2+k_3+2)!}
    \frac{\beta_2^{k_4}}{k_4!}\frac{\beta_3^{k_5}}{k_5!}\nonumber\\
    =&-\bigg(
    \frac{e^{x_3\beta_1}}{x_{32}x_{31}}
    +\frac{e^{x_2\beta_1}}{x_{23}x_{21}}
    +\frac{e^{x_1\beta_1}}{x_{12}x_{13}}
    \bigg)e^{x_2\beta_2+x_3\beta_3}
\end{align}
Here for notational simplicity we have ignored the $E_0$ factors in the exponential, and introduced the shortcut $x_{ij}=-x_{ji}=x_i-x_j$. In the summation over $k_i$'s we applied the following identity
\begin{equation}
    \sum_{n_1,n_2,n_3=0}^\infty\frac{x^{n_1}y^{n_2}z^{n_3}}{(n_1+n_2+n_3+2)!}=
    \frac{e^x}{(x-y)(x-z)}+\frac{e^y}{(y-x)(y-z)}+\frac{e^z}{(z-x)(z-y)}
\end{equation}
Similarly, diagram $(c)$ gives
\begin{align}
    K_c(\beta_i)=&-\sum_{k_1,\dots,k_5=0}^{\infty} x_1^{k_2}x_2^{k_1+k_3+k_5}x_3^{k_4}
    \frac{\beta_1^{k_1+k_2+1}}{(k_1+k_2+1)!}
    \frac{\beta_2^{k_3+k_4+1}}{(k_3+k_4+1)!}
    \frac{\beta_3^{k_5}}{k_5!}\nonumber\\
    =&-\frac{e^{x_2\beta_1}-e^{x_1\beta_1}}{x_{21}}
    \frac{e^{x_2\beta_2}-e^{x_3\beta_2}}{x_{23}}e^{x_2\beta_3}
\end{align}
diagram $(d)$ gives
\begin{align}
    K_d(\beta_i)=&\sum_{k_1,\dots,k_5=0}^{\infty} x_1^{k_2}x_2^{k_1+k_3+k_5}x_3^{k_4}
    \frac{\beta_1^{k_1+k_2+1}}{(k_1+k_2+1)!}
    \frac{\beta_2^{k_3}}{k_3!}
    \frac{\beta_3^{k_4+k_5+1}}{(k_4+k_5+1)!}\nonumber\\
    =&\frac{e^{x_2\beta_1}-e^{x_1\beta_1}}{x_{21}}
    \frac{e^{x_3\beta_3}-e^{x_2\beta_3}}{x_{32}}e^{x_2\beta_2}
\end{align}
diagram (e) gives
\begin{align}
    K_e(\beta_i)=&\sum_{k_1,\dots,k_5=0}^{\infty} x_1^{k_3}x_2^{k_2+k_4}x_3^{k_1+k_5}
    \frac{\beta_1^{k_1+k_2+1}}{(k_1+k_2+1)!}
    \frac{\beta_2^{k_3+k_4+1}}{(k_3+k_4+1)!}
    \frac{\beta_3^{k_5}}{k_5!}\nonumber\\
    =&\frac{e^{x_3\beta_1}-e^{x_2\beta_1}}{x_{32}}
    \frac{e^{x_1\beta_2}-e^{x_2\beta_2}}{x_{12}}e^{x_3\beta_3}
\end{align}
diagram $(f)$ gives
\begin{align}
    K_f(\beta_i)=&\sum_{k_1,\dots,k_5=0}^{\infty} x_1^{k_2}x_2^{k_1+k_3+k_5}x_3^{k_4}
    \frac{\beta_1^{k_1}}{k_1!}
    \frac{\beta_2^{k_2+k_3+k_4+2}}{(k_2+k_3+k_4+2)!}
    \frac{\beta_3^{k_5}}{k_5!}\nonumber\\
    =&\bigg(
    \frac{e^{x_1\beta_2}}{x_{12}x_{13}}
    +\frac{e^{x_2\beta_2}}{x_{23}x_{21}}
    +\frac{e^{x_3\beta_2}}{x_{31}x_{32}}
    \bigg)e^{x_2(\beta_1+\beta_3)}
\end{align}
diagram $(h)$ gives
\begin{align}
    K_h(\beta_i)=&-\sum_{k_1,\dots,k_5=0}^{\infty} x_1^{k_2}x_2^{k_1+k_3+k_5}x_3^{k_4}
    \frac{\beta_1^{k_1}}{k_1!}
    \frac{\beta_2^{k_2+k_3+1}}{(k_2+k_3+1)!}
    \frac{\beta_3^{k_4+k_5+1}}{(k_4+k_5+1)!}\nonumber\\
    =&-\frac{e^{x_1\beta_2}-e^{x_2\beta_2}}{x_{12}}
    \frac{e^{x_3\beta_3}-e^{x_2\beta_3}}{x_{32}}e^{x_2\beta_1}
\end{align}
diagram $(j)$ gives
\begin{align}
    K_j(\beta_i)=&\sum_{k_1,\dots,k_5=0}^{\infty} x_1^{k_1+k_5}x_2^{k_2+k_4}x_3^{k_3}
    \frac{\beta_1^{k_1}}{k_1!}
    \frac{\beta_2^{k_2+k_3+1}}{(k_2+k_3+1)!}
    \frac{\beta_3^{k_4+k_5+1}}{(k_4+k_5+1)!}\nonumber\\
    =&\frac{e^{x_2\beta_2}-e^{x_3\beta_2}}{x_{23}}
    \frac{e^{x_2\beta_3}-e^{x_1\beta_3}}{x_{21}}e^{x_1\beta_1}
\end{align}
diagram $(k)$ gives
\begin{align}
    K_k(\beta_i)=&-\sum_{k_1,\dots,k_5=0}^{\infty} x_1^{k_1+k_5}x_2^{k_2+k_4}x_3^{k_3}
    \frac{\beta_1^{k_1}}{k_1!}
    \frac{\beta_2^{k_2}}{k_2!}
    \frac{\beta_3^{k_3+k_4+k_5+2}}{(k_3+k_4+k_5+2)!}\nonumber\\
    =&-\bigg(
    \frac{e^{x_1\beta_3}}{x_{12}x_{13}}
    +\frac{e^{x_2\beta_3}}{x_{23}x_{21}}
    +\frac{e^{x_3\beta_3}}{x_{31}x_{32}}
    \bigg)e^{x_1\beta_1+x_2\beta_2}
\end{align}
Now we have to collect all these terms together to obtain the non-crossing part of the two-point function, given by
\begin{equation}
    \frac{\theta^2}{E_0^2}\int_0^\pi d\mu_n(\theta_i) K_n(\beta_i)
\end{equation}
where the kernel $K_n$ is obtained by summing over all non-crossing kernels listed above. However, there is one subtlety here: the assignment of integration variables $x_1$ and $x_3$ is in fact arbitrary, which is due to the fact that $d\mu_n(\theta_i)$ is symmetric under the swap $\theta_1\leftrightarrow \theta_3$. By leveraging this symmetry we can symmetrize $K_n(\beta_i)$ with respect to this swap to simplify our result. The result is given by
\begin{equation}\label{noncross_kernel}
    K_n(\beta_i)=2\left[
      e^{\frac{1}{2}(x_1+x_3)\beta}\,\frac{\Phi-\cosh\left(x_{13}\sigma\right)}{x_{12}x_{23}}
      +e^{\frac{1}{2}(x_1+x_2)\beta}\,\frac{\sinh\left(x_{12}\sigma\right)}{x_{13}x_{23}}
      -e^{\frac{1}{2}(x_2+x_3)\beta}\,\frac{\sinh\left(x_{23}\sigma\right)}{x_{12}x_{13}}
    \right]
\end{equation}
Here we have defined 
\begin{align}
    &\beta=\beta_1+\beta_2+\beta_3\nonumber\\
    &\sigma=\tfrac{1}{2}\left(\beta_1-\beta_2+\beta_3\right)
    =\tfrac{1}{2}\beta-\beta_2\nonumber\\
    &\beta_{ij}=-\beta_{ji}=\beta_i-\beta_j
\end{align}
and 
\begin{equation}
    \Phi=e^{\frac{1}{2}(x_{23}-x_{12})\beta_1}\cosh\frac{x_{13}\beta_{23}}{2}
        -e^{\frac{1}{2}(x_{23}-x_{12})\beta_2}\cosh\frac{x_{13}\beta_{13}}{2}
        +e^{\frac{1}{2}(x_{23}-x_{12})\beta_3}\cosh\frac{x_{13}\beta_{12}}{2} 
\end{equation}
or equivalently
\begin{equation}
    \Phi=\sum_{m=1}^{3}(-1)^{m+1}
    e^{\frac{1}{2}(x_{23}-x_{12})\beta_m}\,
    \cosh\frac{x_{13}\beta_{jk}}{2},
    \qquad \{j,k\}=\{1,2,3\}\setminus\{m\},\ j<k .
\end{equation}
for example for $m=1$ we have $\{j,k\}=\{2,3\}$, etc. Notice that when $x_i$ and $x_j$ are brought together the divergences caused by the vanishing denominators cancel each other, and thus the kernel remains finite. For example when $x_1\ra x_3$ the cancellation happens between the last two terms in the parenthesis. 

\begin{figure}[t]
    \centering
    \begin{subfigure}[b]{0.3\textwidth}
        \centering
        \includegraphics[width=\textwidth]{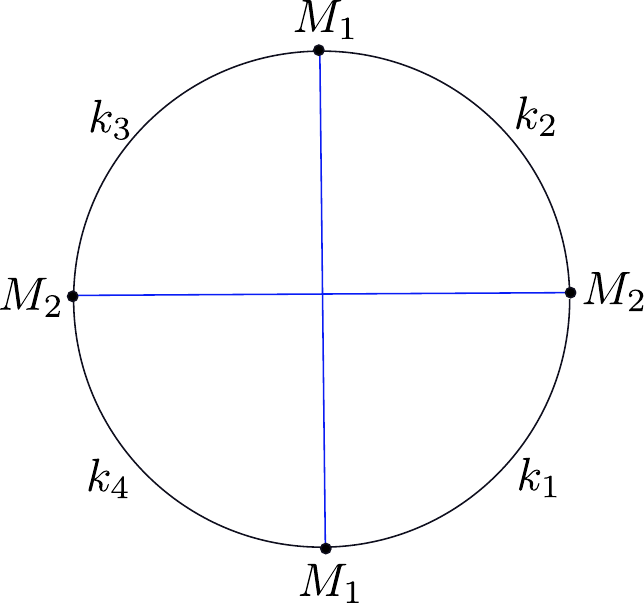}
        \caption{}
    \end{subfigure}
    \hfill
    \begin{subfigure}[b]{0.3\textwidth}
        \centering
        \includegraphics[width=\textwidth]{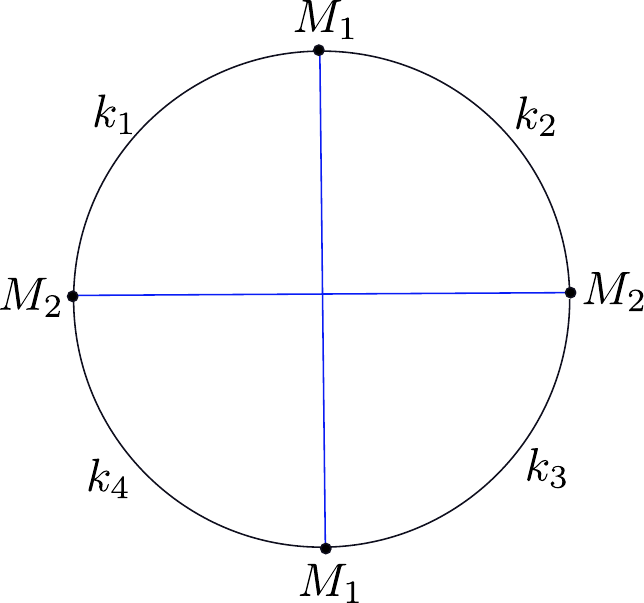}
        \caption{}
    \end{subfigure}
    \hfill
    \begin{subfigure}[b]{0.3\textwidth}
        \centering
        \includegraphics[width=\textwidth]{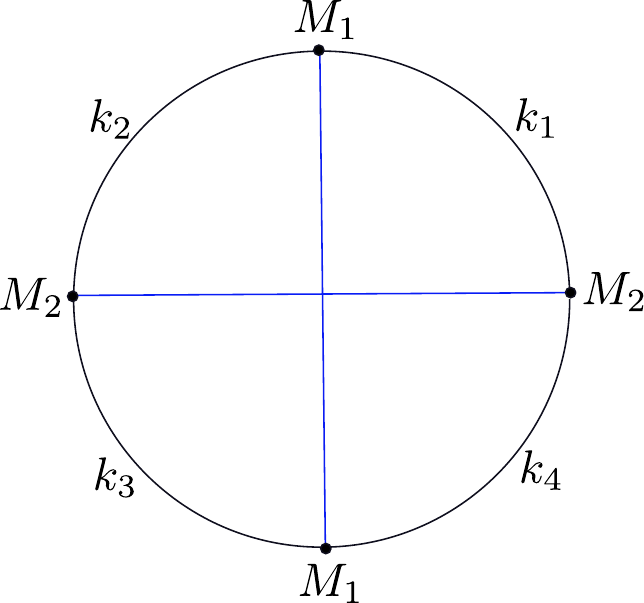}
        \caption{}
    \end{subfigure}
    \caption{The symmetries of the crossing four-point functions. $k_i$ denotes the number of $H$ insertions in each interval, which is associated to $x_i$ in the integrals computing these correlators. The second chord diagram can be obtained from the first one by a reflection, while the third one from a $\f{\pi}{2}$ rotation. Notice that the $\f{\pi}{2}$ rotation symmetry only holds if $M_1$ and $M_2$ chords has identical crossing factors with $H$ chords, otherwise we are only left with a $\pi$ rotation symmetry. }
    \label{fig:crossing_symmetry}
\end{figure}

Now we proceed to the evaluation of the crossing part of the correlator. For diagram $(b)$, by Equation~\ref{crossing} we have 
\begin{equation}
    (b)=\frac{q\theta^2}{E_0^2}\int_0^\pi d\mu_c(\theta_i) K_b(\beta_i)
\end{equation}
where 
\begin{align}
    K_b(\beta_i)=&-\sum_{k_1,\dots,k_5=0}^{\infty} x_1^{k_2}x_2^{k_3}x_3^{k_4}x_4^{k_1+k_5}
    \frac{\beta_1^{k_1+k_2+k_3+2}}{(k_1+k_2+k_3+2)!}
    \frac{\beta_2^{k_4}}{k_4!}\frac{\beta_3^{k_5}}{k_5!}\nonumber\\
    =&-\bigg(
    \frac{e^{x_4\beta_1}}{x_{41}x_{42}}
    +\frac{e^{x_1\beta_1}}{x_{14}x_{12}}
    +\frac{e^{x_2\beta_1}}{x_{24}x_{21}}
    \bigg)e^{x_3\beta_2+x_4\beta_3}
\end{align}
Similarly diagram $(g)$ gives
\begin{align}
    K_g(\beta_i)=&\sum_{k_1,\dots,k_5=0}^{\infty} x_1^{k_2}x_2^{k_3}x_3^{k_4}x_4^{k_1+k_5}
    \frac{\beta_1^{k_1}}{k_1!}
    \frac{\beta_2^{k_2+k_3+k_4+2}}{(k_2+k_3+k_4+2)!}
    \frac{\beta_3^{k_5}}{k_5!}\nonumber\\
    =&\bigg(
    \frac{e^{x_1\beta_2}}{x_{12}x_{13}}
    +\frac{e^{x_2\beta_2}}{x_{21}x_{23}}
    +\frac{e^{x_3\beta_2}}{x_{31}x_{32}}
    \bigg)e^{x_4(\beta_1+\beta_3)}
\end{align}
diagram $(i)$ gives
\begin{align}
    K_i(\beta_i)=&\sum_{k_1,\dots,k_5=0}^{\infty} x_1^{k_2}x_2^{k_3}x_3^{k_4}x_4^{k_1+k_5}
    \frac{\beta_1^{k_1+k_2+1}}{(k_1+k_2+1)!}
    \frac{\beta_2^{k_3}}{k_3!}
    \frac{\beta_3^{k_4+k_5+1}}{(k_4+k_5+1)!}\nonumber\\
    =&\frac{e^{x_4\beta_1}-e^{x_1\beta_1}}{x_{41}}
    \frac{e^{x_3\beta_3}-e^{x_4\beta_3}}{x_{34}}e^{x_2\beta_2}
\end{align}
and finally diagram $(l)$ gives
\begin{align}
    K_l(\beta_i)=&-\sum_{k_1,\dots,k_5=0}^{\infty} x_1^{k_2}x_2^{k_3}x_3^{k_4}x_4^{k_1+k_5}
    \frac{\beta_1^{k_1}}{k_1!}
    \frac{\beta_2^{k_2}}{k_2!}
    \frac{\beta_3^{k_3+k_4+k_5+2}}{(k_3+k_4+k_5+2)!}\nonumber\\
    =&-\bigg(
    \frac{e^{x_2\beta_3}}{x_{23}x_{24}}
    +\frac{e^{x_3\beta_3}}{x_{32}x_{34}}
    +\frac{e^{x_4\beta_3}}{x_{42}x_{43}}
    \bigg)e^{x_4\beta_1+x_1\beta_2}
\end{align}
Again when we sum up the four contributions we can leverage the symmetry of the integration measure, while the relevant symmetry is more complicated than the simple exchange symmetry in the non-crossing case, which cannot be directly read off from the integration measure since the symmetry is not explicit. However there is a simple way to figure out the symmetry without studying the measure in details. In Figure~\ref{fig:crossing_symmetry}, it is easy to see that, when we take $q_1= q_2=q$ the cyclic permutation $x_1\ra x_2\ra x_3\ra x_4\ra x_1$ computes the same chord diagram up to an overall rotation, and therefore gives the same result. 
On the other hand, swapping $x_1\leftrightarrow x_3$ or $x_2\leftrightarrow x_4$ computes the mirror reflections of the same diagram. Therefore, we should average over the eight element group to symmetrize\footnote{In the case where $\tilde q_1\neq \tilde q_2$, the group has only 4 elements as in this case we have to do a $\pi$ rotation to keep the diagram invariant.}. After collecting the terms and symmetrization we get
\begin{equation}
    \frac{q\theta^2}{E_0^2}\int_0^\pi d\mu_c(\theta_i) K_c(\beta_i)
\end{equation}
Where the kernel $K_c(\beta_i)$ is given by 
\begin{align}\label{crossing_kernel}
  K_c(\beta_i)
  =\sum_{j=1}^{4}e^{x_j\beta_2}\Bigg[\;
  &\frac{1}{4D_j}\sum_{\substack{i,k\in C_j\\ i\neq k}}
     \sigma_{ik}\,e^{x_i\beta_1+x_k\beta_3}\nonumber\\
  -\;&\frac{1}{4}\bigg(\frac{1}{D_j}+\frac{1}{D_{\bar\jmath}}\bigg)
     e^{x_{\bar\jmath}(\beta_1+\beta_3)}\nonumber\\
  +\;&\sum_{\substack{a\in C_j\\ a\neq\bar\jmath}}
     \frac{x_{aj}\left(x_{a\bar a}+x_{j\bar\jmath}\right)}{4\,\Delta_{aj}}\;
     e^{x_a(\beta_1+\beta_3)}\;\Bigg]
\end{align}
where we have defined the shorthand notations $\bar{1}=3,\; \bar{2}=4,\;\bar{3}=1,\;\bar{4}=2$, $C_j$ is the set of three indices except $j$, for example $C_1=\{2,3,4\}$. $D_i$'s are defined by
\begin{equation}
  D_1=x_{23}x_{34},\qquad D_2=x_{34}x_{41},\qquad
  D_3=x_{41}x_{12},\qquad D_4=x_{12}x_{23}.
\end{equation}
$\sigma_{ik}$ is an index which takes $1$ whenever $i$ and $k$ are adjacent and $-1$ otherwise:
\begin{equation}
  \sigma_{ik}=
  \begin{cases}
    +1, & \{i,k\}\in\bigl\{\{1,2\},\{2,3\},\{3,4\},\{1,4\}\bigr\},\\[2pt]
    -1, & \{i,k\}\in\bigl\{\{1,3\},\{2,4\}\bigr\},
  \end{cases}
\end{equation}
and finally 
\begin{equation}
  \Delta_{aj}=\prod_{\substack{u<v\\ \{u,v\}\neq\{a,j\},\,\{\bar a,\bar\jmath\}}} x_{uv}
\end{equation}
As in the non-crossing case, the divergence caused by vanishing denominators is only superficial and the expression remains finite when $x_i$'s are brought together. Assembling all pieces together we have
\begin{equation}
    G_2(\beta_1,\beta_2,\beta_3)=G_2^{(0)}(\beta_2,\beta_1+\beta_3)+
    \frac{\theta^2}{E_0^2}\int_0^\pi d\mu_n(\theta_i) K_n(\beta_i)
    +\frac{q\theta^2}{E_0^2}\int_0^\pi d\mu_c(\theta_i) K_c(\beta_i)
\end{equation}
where $G_2^{(0)}(\beta_1,\beta_2)$ is the ordinary DSSYK two-point function given by 
\begin{equation}
    G_2^{(0)}(\beta_1,\beta_2)=\Tr(Me^{\beta_1 H}Me^{\beta_2 H})
\end{equation}

\section{Araki-Woods Factors}
\label{app:b}
In this section we include a short introduction to Araki-Woods factors, interested readers can refer to~\cite{araki1968classification} for details. \cite{Witten:2018zxz} provides a nice introduction to this topic for physicists. For more general knowledge about von Neumann algebras, a nice pedagogical introduction is~\cite{Sorce:2023fdx}. 

First we consider the following infinite tensor product
\begin{equation}
    V=\otimes_{i} V_i
\end{equation}
where each $V_i$ is a $2\times 2$ matrix, which can be understood as the two-qubit state specified by $V_i=u_iv^\dagger_i$, where $u_i$ and $v_i$ are the two-dimensional state vectors of the first and the second qubits. With this representation, operators acting on the first(second) qubit become left(right) multiplications on $V_i$. Furthermore, we require that all but a finite number of $V_i$'s are equal to the maximally mixed density matrix
\begin{equation}
    I_2=\f{1}{\sqrt 2}\begin{pmatrix} 1 & 0\\0 & 1
    \end{pmatrix}
\end{equation}
The inner product between two such strings are defined by
\begin{equation}
    \avg{W,V}=\tr{(W^\dagger V)}
\end{equation}
Strictly speaking, we need to truncate the strings at $n$ where $V_k=W_k=I_2$ for $k>n$ to make the trace well defined. Notice that the choice of $n$ does not affect the result as $\tr (I_2^2)=1$. Also, we define the algebra $\mA_0$ consisting of all infinite strings of the form
\begin{equation}
    M=\otimes_i M_i
\end{equation}
where all but a finite number of $M_i$'s are unit matrices. The algebra acts on the string via left multiplication (that is they act on the first qubit). It is easy to verify that these operators are bounded. Now we can complete the inner product space of strings into a Hilbert space $\mH$ and the algebra $\mA_0$ acting on $\mH$ into a von Neumann algebra $\mA$. It can be proved that $\mA$ is a type II$_1$ factor, with a tracial state $\ket{\w}=\otimes_i I_2$. Physically, the construction above can be understood as taking an infinite number of (maximally entangled) Bell pairs of qubits and allow for operations only on a finite number of them, and include limits of these operators to form the algebra $\mA$.

Type III factors can be constructed in a similar way, it can be shown that replacing $I_2$ with
\begin{equation}
    I_{2,\lam}=\f{1}{\sqrt {1+\lam}}\begin{pmatrix} 1 & 0\\0 & \sqrt\lam\end{pmatrix}
\end{equation}
for $\lam\in(0,1)$ and repeating the construction above produces a type III$_\lam$ factor. We will not go through the proof here but only point out that it is easy to see that the state $\otimes I_{2\lam}$ is no longer tracial as expected for a type III factor. Type III$_1$ factors requires some extra work, one way to construct it is to repeat the construction with the following $3\times 3$ matrix
\begin{equation}
    I_{3,\lam_1\lam_2}=\f{1}{\sqrt {1+\lam_1+\lam_2}}\begin{pmatrix} 1 & 0 & 0\\0 & \sqrt{\lam_1} & 0\\
    0 & 0 & \sqrt{\lam_2}\end{pmatrix}
\end{equation}
In fact, the type of the algebra is controlled by the entanglement spectrum of the state. Namely, we first work out the modular operator of the state, which can be schematically written as
\begin{equation}
    \Delta_\Psi=\prod_i\rho_{1i}\otimes\rho_{2i}^{-1}
\end{equation}
where $\Psi$ is the state we take to evaluate the modular operator, $\rho_{1,2i}$ are the reduced density matrices for the first and the second qubit in the i'th pair, keep in mind that $\rho_{2i}$ acts by right multiplication. Now we consider the spectrum of the modular operator, after some simple algebra it can be shown to be
\begin{equation}
    \text{Spec}(\Delta_\Psi)=\{\prod_i\lam_i^{n_i}|n_i\in\mathbb Z\}
\end{equation}
for a state specified by the diagonal matrix $I=\frac{1}{\sqrt{1+\sum_i\lam_i}}\diag{(1,\lam_1,\lam_2\ldots ,\lam_n)}$. The Araki-Woods factors can be shown to be
\begin{equation}
    \begin{cases}
        \text{type II}_1\quad \text{Spec}(\Delta_\Psi)=\{1\}\\
        \text{type III}_\lam\quad \text{Spec}(\Delta_\Psi)=\{\lam^n|n\in\mathbb Z\}\\
        \text{type III}_1\quad \text{Spec}(\Delta_\Psi)=\mathbb R_+
        
    \end{cases}
\end{equation}
Thus, Araki-Woods factors give us some intuitive understanding of what type II and III factors look like. In quantum field theory, we usually imagine that there is an infinite number of entangling qubits between a subregion and its complement. The number of entangling qubit pairs diverges as we are removing the high energy cutoff, allowing for modes with arbitrarily high energy.

\end{appendix}
\end{document}